\documentclass{article}
\usepackage[strings]{underscore}
\usepackage[british]{babel}
\usepackage{graphicx}
\usepackage{subcaption}
\usepackage{multirow}
\usepackage[a4paper,top=2cm,bottom=2cm,left=3cm,right=3cm,marginparwidth=1.75cm]{geometry}
\usepackage{listings}
\usepackage[table]{xcolor}
\usepackage{amsmath}
\usepackage[colorlinks=true, allcolors=blue]{hyperref}
\usepackage{natbib}
\usepackage{amssymb}
\usepackage{tabularx}
\usepackage[utf8]{inputenc}
\usepackage{longtable}
\usepackage{tikz}
\usetikzlibrary{positioning,arrows.meta,backgrounds,fit,calc}
\usepackage{textcomp}
\usepackage{newunicodechar}
\newunicodechar{−}{-}
\usepackage{xltabular}
\usepackage{colortbl}
\usepackage{enumitem}
\usepackage[most]{tcolorbox}
\usepackage{bm}

\tcbset{
  stepstyle/.style={
    enhanced, breakable=false, arc=2pt,
    boxrule=0.4pt, colframe=black!25, colback=white,
    colbacktitle=black!8, coltitle=black,
    fonttitle=\bfseries\small,
    left=5pt, right=5pt, top=3pt, bottom=3pt,
    toptitle=2.5pt, bottomtitle=2.5pt,
    before skip=4pt, after skip=4pt, fontupper=\small
  }
}
\newtcolorbox{stepbox}[2]{stepstyle, title={#1\\[1pt]\normalfont\itshape #2}}
\newtcolorbox{randbox}{stepstyle, colframe=teal!55, colback=teal!8,
  colbacktitle=teal!18, title={\textcolor{teal!60!black}{Random baseline bridge}}}
\newtcolorbox{fixbox}{stepstyle, colframe=orange!70!black, colback=orange!8,
  colbacktitle=orange!22, title={\textcolor{orange!60!black}{Fixed baseline bridge}}}

\definecolor{stepshade}{gray}{0.91}

\title{Bridging disconnected networks and single-arm studies with multilevel network meta-regression (ML-NMR-B)}

\author{Samuel J. Perren\textsuperscript{1}, Hugo Pedder\textsuperscript{2}, Nicky J. Welton\textsuperscript{2}, David M. Phillippo\textsuperscript{2}\\[1em]
\small \textsuperscript{1}School of Mathematics, University of Bristol, Bristol, UK\\
\small \textsuperscript{2}Population Health Sciences, Bristol Medical School, University of Bristol, Bristol, UK\\[0.5em]
\small Corresponding author: S. J. Perren, \href{mailto:samuel.perren@bristol.ac.uk}{samuel.perren@bristol.ac.uk}}

\begin{document}
\maketitle

\begin{abstract}
Network meta-analysis (NMA) synthesises evidence from multiple trials to estimate relative effects between interventions, informing healthcare decisions. Standard NMA requires a connected network of randomised trials. With disconnected networks or single-arm studies, population-adjusted unanchored indirect comparisons are often performed, relying on the strong assumption that absolute outcomes are exchangeable between populations once all prognostic factors and effect modifiers are adjusted for (conditional constancy of absolute effects). Multilevel network meta-regression (ML-NMR) combines individual patient data and aggregate data to adjust for population differences across networks of any size, producing estimates in any target population, but requires a connected network. We present ML-NMR with bridging (ML-NMR-B), which extends ML-NMR to disconnected networks and single-arm studies.

Disconnected evidence is joined using either a fixed baseline bridge, which assumes two similar studies share the same adjusted baseline, or a two-stage random baseline bridge, which treats adjusted baselines as exchangeable and propagates uncertainty from unobserved between-study differences. We provide tools to assess the conditional constancy of absolute effects assumption: between-study baseline heterogeneity, population overlap, cross-validated predictive performance, and sensitivity analyses across bridging choices.

In an artificially disconnected plaque psoriasis network, the random baseline bridge applied to all disconnected studies gave estimates most consistent with the fully-connected network. Remaining discrepancies most likely reflect unobserved population differences, which overlap on observed covariates cannot detect.

ML-NMR-B enables population-adjusted comparisons across disconnected evidence networks of any size while making their assumptions explicit, and produces estimates for any target population of interest. Methods are implemented in the multinma R package.
\end{abstract} 

\section*{Highlights}

\subsection*{What is already known?}
\begin{itemize}
    \item Multilevel network meta-regression (ML-NMR) is a population adjustment method that synthesises individual patient data and aggregate data to estimate relative treatment effects in networks of any size, and can estimate effects in any population of interest.
    \item ML-NMR requires a connected network of randomised trials, so it cannot include disconnected sub-networks or single-arm studies, which are increasingly common in health technology assessment.
\end{itemize}

\subsection*{What is new?}
\begin{itemize}
    \item ML-NMR with bridging (ML-NMR-B) extends ML-NMR to disconnected networks and single-arm studies, using either a fixed baseline bridge or a two-stage random baseline bridge.
    \item We provide methods to assess the plausibility of the conditional constancy of absolute effects assumption using baseline heterogeneity, population overlap, cross-validated predictive performance and sensitivity analyses across bridging choices.
    \item In a plaque psoriasis case study, the random baseline bridge applying the predictive prior to all disconnected studies gave estimates most consistent with the fully connected network.
\end{itemize}

\subsection*{Potential impact for RSM readers}
\begin{itemize}
    \item Analysts can carry out population-adjusted syntheses of disconnected and single-arm evidence in networks of any size within a single coherent model, implemented in the \texttt{multinma} R package.
    \item The framework makes the bridging assumption explicit and gives practical tools for judging its plausibility, rather than leaving the assumption implicit.
    \item Because estimates may be sensitive to the choice of bridging study, sensitivity analyses with a set of plausible bridging models guided by clinical expertise should be routine.
\end{itemize}

\section{Introduction}  
Network meta-analysis (NMA) is a method to pool published summary treatment effects from randomised controlled trials to obtain estimates of relative treatment effects between multiple treatments \cite{dias2018network}. NMA is routinely used to inform decisions as to which treatments are effective or cost-effective, but requires that the trials form a connected network of comparisons where there is a path of evidence joining any two treatments in the network \cite{dias2014generalised}. NMA relies on the constancy of relative effects assumption \cite{phillippo2016nice}, also referred to as exchangeability \cite{salanti2014evaluating} or transitivity \cite{dias2018network}. This requires any effect modifiers to be similarly distributed across all trials, though it allows for imbalances in prognostic factors between trials in a connected network as these are cancelled out by randomisation.  

Population adjustment methods use individual participant data (IPD) from one or more studies to adjust for differences in the distribution of covariates between study populations \citep{phillippo2016nice}. Matching-Adjusted Indirect Comparison (MAIC) reweights the IPD so that its covariate means match those reported in the aggregate study \citep{signorovitch2010comparative}, while Simulated Treatment Comparison (STC) fits an outcome regression to the IPD and uses it to predict outcomes in the aggregate study population \citep{ishak2015simulation}. Both are limited to pairwise comparisons between two studies and do not generalise to larger networks of treatments. Neither can produce estimates for any population other than that of the aggregate study, which may not be the decision target population. 

Multilevel network meta-regression (ML-NMR) was developed to address these limitations \citep{phillippo2020multilevel}. ML-NMR defines an individual-level regression model fitted directly to individuals in IPD studies, and incorporates studies with aggregate data (AgD) by integrating the individual-level likelihood over the joint distribution of covariates in each study to obtain an aggregate-level likelihood. Through this integration step, ML-NMR avoids aggregation bias and non-collapsibility bias. ML-NMR can be applied in networks of any size, and can produce estimates in any chosen target population for decision-making \citep{phillippo2023validating}.

\begin{figure}[!h] 
  \centering 
  \includegraphics[width=0.8\linewidth]{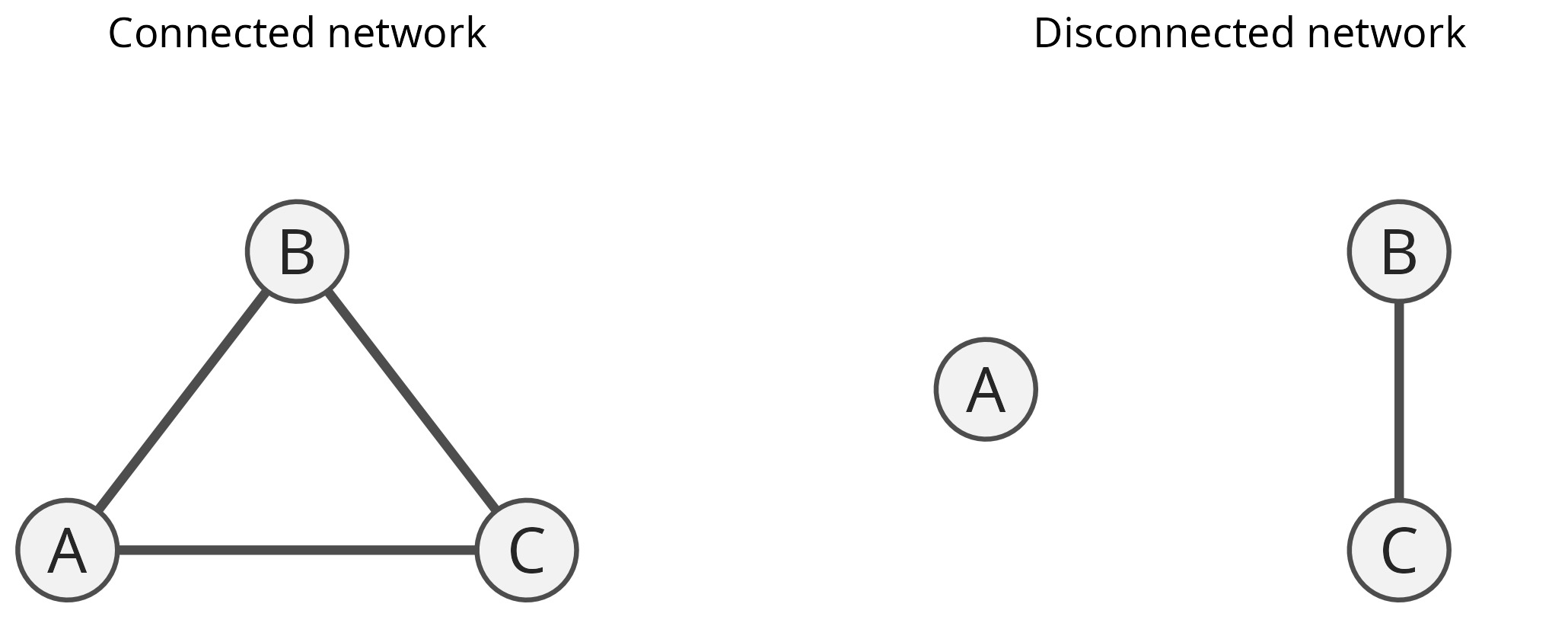}
  \caption{Left: a standard connected network, where all treatments are connected by a path of RCT evidence. Right: a disconnected network, where B and C are linked by an RCT but A comes from a single-arm study with no direct comparator}
  \label{fig:connected vs disconnected}
\end{figure}

Healthcare policy makers, such as those conducting Health Technology Assessments (HTAs), are increasingly confronted with disconnected networks of evidence, in which there is no path of randomised evidence joining the treatments of interest, and with single-arm non-randomised studies which cannot enter a standard NMA at all (Figure~\ref{fig:connected vs disconnected} shows an example). Comparisons across such a gap are termed ``unanchored'', since they are not connected by a common comparator. Unanchored comparisons are becoming increasingly common in HTA: population adjustment was used in 7\% (18/268) of NICE technology appraisals published between 2010 and 2018, of which 89\% (16/18) were unanchored and used MAIC \citep{phillippo2019population}. In 56\% (10/18) of these appraisals the treatment network was larger than a single pairwise comparison, which MAIC or STC methods cannot accommodate. ML-NMR, which handles networks of any size in the connected setting, has yet to be developed for disconnected networks or single-arm studies.

Because there is no randomisation between the treatments being compared, an unanchored comparison requires the assumption of \textit{conditional constancy of absolute effects}: that once all effect-modifying and prognostic covariates have been adjusted for, absolute outcomes are exchangeable across studies, and can therefore be reliably predicted from one population into another. This is a far stronger requirement than the (conditional) constancy of relative effects assumption underpinning a connected NMA or ML-NMR, since imbalances in prognostic factors no longer cancel. It is also difficult to verify, and there is a lack of methods for assessing whether it holds \citep{phillippo2016nice}. 

Several approaches for synthesising larger networks of disconnected evidence have been proposed, many of which involve borrowing strength from other sources of evidence or incorporating additional modelling on treatment effects parameters (e.g. class effects NMA) or outcomes (e.g. multivariate NMA) \citep{stevens2018review}. When only aggregate data are available, one option is to make assumptions about the study intercept parameters. Thom et al.\citep{doi:10.1177/0272989X221097081} proposed two such methods. Reference prediction fits a random effects model on the intercepts of the studies connected to the network reference treatment, deriving a predictive distribution for the absolute response on that treatment which is then used to estimate the reference response in the disconnected studies. Aggregate-level matching instead matches a disconnected or single-arm study to a connected study with similar design and aggregate patient-level covariates, and uses the intercept of the latter for the former. Béliveau et al.\citep{beliveau2017network} assumed all study intercept parameters are exchangeable and drawn from a common distribution, restoring connectivity in a single-stage model.

The limitation of the Thom et al. methods is that without IPD they cannot adjust for differences between the study populations at the individual level. Reference prediction requires the very strong unconditional constancy of absolute effects assumption, that unadjusted absolute outcomes are directly comparable across studies, and aggregate-level matching relaxes this only approximately, by balancing reported covariate means. Where populations differ in prognostic factors or effect modifiers, this assumption fails, and Béliveau et al. show that performance deteriorates when disconnected sub-networks differ in baseline risk (response on the reference treatment). Imposing exchangeability of intercept parameters globally in a single-stage model, as in Béliveau et al., shares information on absolute outcomes across the whole network, breaking the randomisation within the sub-networks that were originally connected, which can introduce bias. Thom et al. themselves recommend that where IPD are available, population adjustment methods should be used instead \citep{doi:10.1177/0272989X221097081}.

Where IPD are available, MAIC and STC enable covariate-adjusted unanchored indirect comparisons, weakening the unconditional constancy of absolute effects assumption to a conditional one. However, neither method can assess whether this assumption is plausible, and both remain dependent on all relevant prognostic factors and effect modifiers being measured and adjusted for.

What is required is an approach that adjusts for differences between study populations using available IPD, scales to disconnected networks of any size rather than to a single pairwise comparison, incorporates single-arm studies, and produces estimates in any chosen target population. Moreover, we require practical tools for assessing whether the strong conditional constancy of absolute effects assumption that underpins analyses in disconnected networks is plausible.

In this paper, we extend the ML-NMR framework to disconnected networks and single-arm studies, an approach we call ML-NMR with bridging (ML-NMR-B). We set out a network bridging framework describing how to reconnect sub-networks, using either a \emph{fixed baseline bridge} model that combines the intercept parameters of two studies judged sufficiently exchangeable, or a two-stage \emph{random baseline bridge} model that derives a predictive distribution for the study-specific intercepts and uses it to propagate uncertainty due to unobserved differences when reconnecting the disconnected studies. Because ML-NMR adjusts for differences in patient characteristics, these bridges require only conditional constancy of absolute effects, a weaker assumption than the unconditional constancy required by the aggregate-data approaches. 

We then propose practical methods for assessing that assumption. First, we develop an approach for comparing study populations based on their full joint covariate distributions, via a propensity score model from which we propose the overlap Effective Sample Size (ESS) as a measure of population similarity. Second, we use cross-validated predictive performance to check that the outcome model predicts absolute outcomes with sufficient accuracy given the observed covariates. Third, for the random baseline bridge, we use the between-study standard deviation in baseline risk from the first-stage synthesis to quantify the residual variation in absolute outcomes attributable to unobserved factors. Fourth, we propose a set of sensitivity analyses across plausible bridging strategies to assess the extent to which conclusions depend on that choice. We apply these methods to a network of treatments for plaque psoriasis, artificially disconnected so that results can be benchmarked against the fully connected gold standard, and discuss the implications for HTA. All methods are implemented in the R package \texttt{multinma} \citep{multinma}.

\section{Methods}
We begin by setting out the mathematical framework for ML-NMR \cite{phillippo2020multilevel, phillippo2023validating, phillippo2026multilevel}. We then extend this to disconnected networks and single-arm studies through a network bridging framework that reconnects sub-networks using random or fixed effects on the study-specific intercept parameters.

\subsection{Multilevel network meta-regression}
Given outcomes $y_{ijk}$ for individual $i$ on treatment $k$ in study $j$, the ML-NMR model for studies with IPD is written 
\begin{subequations}\label{eqn:mlnmr_ipd}
\begin{align}
    y_{ijk} &\sim \pi_\mathrm{Ind}(\theta_{ijk}) \label{eq:eq1} \\[2ex]
    g(\theta_{ijk}) &= \eta_{jk}(\bm{x}_{ijk}) = \mu_j + \bm{x}_{ijk}^T(\bm{\beta}_1 + \bm{\beta}_{2k}) + \gamma_k \label{eq:linpred}
\end{align}
\end{subequations}

Equation (\ref{eq:eq1}) defines the individual level likelihood, where the outcome $y_{ijk}$ is assumed to follow a distribution $\pi_\mathrm{Ind}(\cdot)$ with expected value $\theta_{ijk}$, for example a Bernoulli distribution for binary outcomes or a Normal distribution for continuous outcomes. Equation (\ref{eq:linpred}) defines the linear predictor $\eta_{jk}$, which is related to the expected outcome via the link function $g(\cdot)$. $\mu_j$ is the study-specific intercept for study $j$. $\bm{\beta}_1$ captures the prognostic effects of the covariates $\bm{x}_{ijk}$. These are factors that influence the outcome regardless of the treatment received. $\bm{\beta}_{2k}$ represents the effect modifiers, which describe how the relative effect of treatment $k$ changes in response to an individual's characteristics. $\gamma_k$ represents the mean relative treatment effect of treatment $k$ compared to the network reference treatment.

The ML-NMR model can be written for studies with aggregate data as

\begin{subequations}\label{eqn:mlnmr_agd}
\begin{align}
    y_{\bullet jk} &\sim \pi_\mathrm{Agg}(\theta_{\bullet jk}) \label{eq:eq3} \\[2ex]
    \theta_{\bullet jk} &= \int_{\mathfrak{X}} g^{-1}\{\eta_{jk}(\bm{x})\} f_{jk} (\bm{x}) d\bm{x} \label{eq:eq4}
\end{align}
\end{subequations}

Equation (\ref{eq:eq3}) defines the aggregate-level likelihood for a study $j$ providing summary outcome data on treatment $k$. Here, $y_{\bullet jk}$ represents the observed summary outcome, such as the number of events or mean outcome. $\pi_\mathrm{Agg}(\cdot)$ denotes a suitable likelihood function for these summary data, and $\theta_{\bullet jk}$ is the expected summary outcome. Equation (\ref{eq:eq4}) is the core of the ML-NMR method, as it links the individual-level regression model to the aggregate-level likelihood. The expected summary outcome $\theta_{\bullet jk}$ is calculated by integrating the inverse-link of the linear predictor, $g^{-1}\{\eta_{jk}(\bm{x})\}$, over the joint distribution of covariates in that study population, $f_{jk}(\bm{x})$, across the covariate space $\mathfrak{X}$. By performing this integration, ML-NMR avoids the aggregation bias that would occur if study-level covariate means were simply plugged in to a non-linear model. 
A generalisation of this integration approach extends ML-NMR to survival outcomes \cite{phillippo2026multilevel}, and all the methods presented in this paper apply equally to survival outcomes.
After fitting, the ML-NMR model can be used to produce population-average predictions in any target population of interest by averaging or integrating predictions over the target population \citep{phillippo2020multilevel,phillippo2023validating}.

The study-specific intercept parameters $\mu_j$ correspond to the baseline risk on the network reference treatment in study $j$ after adjustment for covariates. We will refer to these as \emph{study baselines}, and now propose a framework for synthesising disconnected networks and single-arm studies via assumptions on these baseline parameters.

\subsection{Network bridging models}

In a standard connected network, ML-NMR treats the study-specific intercepts $\mu_j$ as independent effects, so that the relative treatment effects are only informed by randomised evidence. However, when the network is disconnected, the relative treatment effects between sub-networks can no longer be compared without making assumptions about these baseline parameters. ML-NMR-B reconnects these sub-networks by making different assumptions on the baseline parameters $\mu_j$. Bridging relies on the assumption of conditional constancy of absolute effects, and we set out how its plausibility may be assessed in Section~\ref{sec:assumptions}.

Let $\mathcal{G}_1, \mathcal{G}_2, \ldots, \mathcal{G}_S$ denote the $S$ disconnected sub-networks, where study $j$ belongs to sub-network $\mathcal{G}_s$ if $j \in \mathcal{G}_s$. The reference sub-network, containing the network reference treatment, is denoted $\mathcal{G}_1$. The studies connected to the network reference are indexed $j = 1, \dots, n$, and the disconnected studies, which lie in the non-reference sub-networks $\mathcal{G}_2, \dots, \mathcal{G}_S$, are indexed $j' = 1, \dots, n'$, where $n \geq 1$ and $n' \geq 1$. The sections that follow describe a single bridge joining $\mathcal{G}_2$ to the reference sub-network $\mathcal{G}_1$. When there are more than 2 sub-networks ($S > 2$), a separate bridge is required for each non-reference sub-network, and these need not be of the same type: one sub-network might be joined by a random baseline bridge and another by a fixed baseline bridge, depending on the data available in each. Both the random and fixed baseline bridges are implemented in the \texttt{multinma} R package \citep{multinma}, which can handle multiple bridges when there are more than 2 sub-networks.

\subsubsection{Random baseline bridge}
\label{sec:random}
Random baseline bridging assumes that the study baselines used for the bridge are exchangeable, i.e.\ drawn from a common distribution. Typically all studies in $\mathcal{G}_1$ and one or more studies in the disconnected sub-network on the other side of the bridge (e.g.\ $\mathcal{G}_2$) are used. We adopt a two-stage approach to avoid biasing all of the other relative effects in the network by sharing non-randomised information.

In the first stage, which we term baseline synthesis, the study baselines in $\mathcal{G}_1$ are used to estimate a random effects predictive distribution for the baseline parameter in a new study. In the second stage, this predictive distribution is used as an informative prior for the baselines in the disconnected sub-network $\mathcal{G}_2$. This two-stage approach allows the relative effects between disconnected treatments to be estimated without breaking randomisation within each connected sub-network, while ensuring that the uncertainty from the baseline synthesis is appropriately propagated throughout the model.

\paragraph{Stage 1: Baseline synthesis} 
We fit an ML-NMR model to the whole network, with random effects on the baseline parameters for studies in the reference sub-network $\mathcal{G}_1$, replacing the independent prior distribution on $\mu_j$ in \eqref{eqn:mlnmr_ipd} and \eqref{eqn:mlnmr_agd} with

\begin{align}
    \mu_j \sim N(m_\mu, \tau^2_\mu),
\end{align}

where $m_\mu$ represents the mean study baseline across the studies in $\mathcal{G}_1$. Studies outside $\mathcal{G}_1$ are included with independent baselines, so their data (IPD or aggregate) inform the baseline synthesis only through the shared regression coefficients. The parameter $\tau_\mu$ denotes the between-study standard deviation in baselines, which reflects the residual variation in adjusted absolute outcomes across studies due to unobserved prognostic factors and effect modifiers. Because the effects of observed prognostic factors and effect modifiers are already accounted for within the ML-NMR regression framework, $\tau_\mu$ specifically captures the remaining unexplained variation between trial populations, which can also be useful for judging the extent of any unobserved differences between studies and the validity of the conditional constancy of absolute effects assumption (Section~\ref{sec:baseline-het}). From this baseline synthesis, we derive the posterior predictive distribution for the baseline of a hypothetical new study, denoted $\mu_\mathrm{new}$:

\begin{align}
\mu_\mathrm{new} \mid m_\mu, \tau_\mu \sim N(m_\mu, \tau_\mu^2).
\end{align}

This predictive distribution is the expected absolute outcome on the network reference treatment for an individual in a new study at the reference level of the covariates. This distribution captures uncertainty due to unexplained variation in the study baselines.

To use this predictive distribution as a prior in Stage 2, it must be given a parametric form. The posterior predictive distribution of $\mu_\mathrm{new}$ also includes the uncertainty in estimating $m_\mu$ and $\tau_\mu$, and is therefore well-described by a Student's $t$ distribution $t_{\hat\nu}(\hat m, \hat s)$. We estimate the location $\hat m$, scale $\hat s$ and degrees of freedom $\hat\nu$  by maximum likelihood from the posterior samples of $\mu_\mathrm{new}$.

\paragraph{Stage 2: ML-NMR with predictive prior distributions} 

Next, we analyse all trials in $\mathcal{G}_1$ and $\mathcal{G}_2$ in a single standard ML-NMR model with independent baseline parameters, as defined in equations \eqref{eqn:mlnmr_ipd} and \eqref{eqn:mlnmr_agd}. The difference now is that we assign different prior distributions to the study baselines depending on which sub-network each study is from.

For studies $j$ in $\mathcal{G}_1$, the baselines $\mu_j$ receive vague priors, for example $N(0, 100^2)$, while for studies $j'$ in the disconnected sub-network $\mathcal{G}_2$, the baselines $\mu_{j'}$ are assigned an informative prior equal to the Student's $t$ approximation of the predictive distribution derived in the previous stage, $t_{\hat\nu}(\hat m, \hat s)$.

\begin{align} 
\mu_j &\sim N(0, 100^2) & \text{for }j \in \mathcal{G}_1 &\text{ (Vague prior)} \\
\mu_{j'} &\sim t_{\hat\nu}(\hat m, \hat s) & \text{for }j' \in \mathcal{G}_2 &\text{ (Predictive distribution)}
\end{align}

This two-stage approach reconnects the network without introducing bias to relative effects within sub-networks. Connectivity is restored by anchoring disconnected treatment effects with the predictive distribution on the baselines.

\subsubsection{Fixed baseline bridge}
\label{sec:fixed}
For a fixed baseline bridge, we identify a pair of anchor studies $j$ in the reference sub-network $\mathcal{G}_1$ and $j'$ in the disconnected sub-network $\mathcal{G}_2$ and assume that their baseline parameters are identical:

\begin{align}
\mu_j = \mu_{j^{\prime}} = \mu_\mathrm{bridge}
\end{align}

Here, $\mu_\mathrm{bridge}$ represents a single shared study baseline. By making this assumption, the two trials are effectively modelled as a single combined multi-arm study, after adjusting for differences between them in the observed prognostic factors and effect modifiers included in the model. This shared baseline parameter anchors the relative treatment effects in the disconnected sub-network $\mathcal{G}_2$ to the reference network $\mathcal{G}_1$, allowing for relative treatment effects to be estimated between the disconnected sub-networks. 

The fixed baseline bridge makes a different assumption to the random baseline bridge.  Whereas the random baseline bridge assumes the adjusted baselines of all bridged studies are exchangeable, allowing for residual variation between them through the random effect, the fixed baseline bridge assumes the adjusted baselines of a single anchor pair of studies are identical. The fixed baseline bridge may be useful where too few studies inform the study baselines in $\mathcal{G}_1$ for a random effects distribution to be estimated, or where the conditional constancy of absolute effects can only be considered plausible for a single pair of studies. 

This method can be implemented using internal trials already present within the sub-networks or with an external study, such as a single-arm observational study, that evaluates a treatment in $\mathcal{G}_1$ already connected to the network reference. We refer to these as internal and external fixed baseline bridges respectively. Because external (and particularly observational) studies may differ systematically in design, inclusion criteria, or outcome measurement, the conditional constancy of absolute effects assumption can be harder to justify here than for internal trials, and careful clinical and methodological assessment is required.

\section{The network bridging process and assumptions}
\label{sec:process}

Extending ML-NMR to a disconnected network is not a single modelling choice. It requires a sequence of judgements about which parameters the disconnected evidence can identify, how similar the populations being joined are, and what type of bridge the available data can support. These all must be considered alongside key assumptions. Figure~\ref{fig:bridging-process} summarises the key issues to consider.

\begin{figure}[p]
\centering
\caption{Summary of key questions and tasks to address during the network bridging process, with cross-references to the corresponding sections describing the relevant methods in full.}
\label{fig:bridging-process}
\vspace{2pt}
\begin{tikzpicture}
\node[inner sep=0pt] (steps) {%
\begin{minipage}{\linewidth}
\setlist[itemize]{nosep, leftmargin=1.2em, topsep=2pt, parsep=0pt, partopsep=0pt}
\footnotesize
\begin{stepbox}{Data exploration}{What does the available evidence allow us to estimate?}
\begin{itemize}
\item Does each sub-network contain randomised comparisons? Are IPD available? Consider which effect modifier interactions can be estimated. Are additional identifying assumptions needed?
\item How similar are the populations in both observed and unobserved characteristics? Compare studies across sub-networks using overlap ESS\% and clinical judgement.
\item Are there a sufficient number of studies to estimate the random baseline bridge?
\end{itemize}
Sections~\ref{sec:identifiability} and \ref{sec:selecting}.
\end{stepbox}

\begin{stepbox}{Model fitting}{How is each bridge implemented?}
Where the data allow, we recommend the random baseline bridge, with the fixed baseline bridge and other plausible choices as sensitivity analyses.\par
\vspace{4pt}
\noindent
\begin{minipage}[t]{0.4\linewidth}
\begin{randbox}
\begin{itemize}
\item Stage 1 synthesises the study baselines from one sub-network into a predictive distribution for a new study baseline
\item Stage 2 applies this as an informative prior for the baselines in the disconnected network or single-arm studies
\end{itemize}
Section~\ref{sec:random}.
\end{randbox}
\end{minipage}\hfill
\begin{minipage}[t]{0.56\linewidth}
\begin{fixbox}
\begin{itemize}
\item Between two disconnected sub-networks, select an anchor study from each to form the bridge. With more than two sub-networks, each bridge is chosen separately
\item An internal bridge uses two trials already in the network. An external study, such as a single-arm or observational study, may also be used to form the bridge
\end{itemize}
Section~\ref{sec:fixed}.
\end{fixbox}
\end{minipage}
\end{stepbox}

\begin{stepbox}{Model and assumptions checking}{What assumptions does the fitted model rely on?}
\begin{itemize}
\item Assess the conditional constancy of relative effects assumption within the connected evidence: consider between-study heterogeneity, inconsistency where closed loops exist. Is there evidence of unobserved effect modification?
\item Are any additional identifying assumptions made, such as the shared effect modifier assumption? Are these reasonable, and can they be relaxed or explored in more detail?
\item How well does the model predict outcomes? Evaluate predictive performance using cross-validation, using measures appropriate to the outcome type, as a check that the covariates are informative and the outcome model is adequately specified.
\end{itemize}
Sections~\ref{sec:connected-assumptions} and \ref{sec:predictive}.

\vspace{2pt}
\noindent
\begin{minipage}[t]{0.64\linewidth}
\begin{randbox}
\begin{itemize}
\item Is the between-study standard deviation of the baseline $\tau_\mu$ well estimated from the available data? Compare the prior and posterior distribution for $\tau_\mu$.
\item Judge the magnitude of $\tau_\mu$ relative to the treatment effects being estimated. How much residual variation due to unobserved factors is present?
\end{itemize}
Section~\ref{sec:baseline-het}.
\end{randbox}
\end{minipage}\hfill
\begin{minipage}[t]{0.32\linewidth}
\begin{fixbox}
\begin{itemize}
\item Judge whether the anchor pair is comparable enough for conditional constancy of absolute effects to hold exactly
\end{itemize}
Section~\ref{sec:selecting-practice}.
\end{fixbox}
\end{minipage}%
\end{stepbox}

\begin{stepbox}{Sensitivity analysis}{How sensitive are the results to the bridging choices?}
\begin{itemize}
\item Do the conclusions agree between models with fixed and random baseline bridges, and different choices of anchor studies?
\item Where results diverge, this may indicate unobserved differences between study populations. Use clinical judgement, overlap effective sample size, predictive performance, and heterogeneity in baseline risk ($\tau_\mu$) to indicate which modelling choices are more credible.
\end{itemize}
Section~\ref{sec:sensitivity}.
\end{stepbox}

\end{minipage}};
\begin{scope}[on background layer]
  \draw[dotted, line width=1pt, black!35]
    ($(steps.north)+(0,2pt)$) -- ($(steps.south)-(0,2pt)$);
\end{scope}
\end{tikzpicture}
\end{figure}

\subsection{Data requirements and identifiability}
\label{sec:identifiability}

The standard ML-NMR data requirements still apply to ML-NMR in disconnected networks \citep{phillippo2020multilevel,phillippo2023validating}.
Each treatment requires either IPD or a sufficient number of AgD studies at a range of covariate values, in order to estimate the corresponding effect modifier interactions.
When sufficient data are not available, additional identifying assumptions such as the ``shared effect modifier assumption'' may be used to support estimation \citep{phillippo2020multilevel,phillippo2023validating}.
The key difference for ML-NMR in disconnected networks is that the baseline $\mu_j$ for a disconnected study, which corresponds to the absolute outcome on the network reference treatment in that population, carries no information from the study itself, since the reference treatment is not observed there. It must instead be supplied by the bridge.
However, relative treatment effects and any effect modification within the disconnected sub-network must still be identified from the available trial data.

Three scenarios may arise, with the type of data determining the degree of identifiability. When the disconnected evidence includes a randomised trial with IPD, its prognostic effects and effect modifiers are identified within-study exactly as in a connected analysis, and the bridge supplies only the baseline. When the disconnected evidence is a single-arm study with IPD, the prognostic effect and effect modifier conflate, because there is no internal comparator to separate them, so this evidence contributes information only on the effect of prognostic factors. When the disconnected evidence is a single-arm AgD study, this does not inform either the estimation of prognostic or effect modifying terms.

Where they cannot be estimated from the available data, a simplifying assumption about the effect modifier interactions is required. For example, this could be a shared effect modifier assumption \cite{phillippo2020multilevel}, or interactions could be assumed to be zero (no effect modification), or given informative prior distributions.

\subsection{Selecting studies to form the bridge}
\label{sec:selecting}
To link disconnected sub-networks we must identify anchor studies that are most suitable for establishing a bridge, those that we judge would have similar absolute outcomes overall if given the same treatment, after adjusting for differences in observed prognostic factors and effect modifiers.
In other words, we need to select anchor studies for which conditional constancy of absolute effects can be assumed to hold.
This judgement rests on two things: how similar the populations are on observed covariates, so that the adjustment does not rely on extrapolation, and whether they are likely to be similar in unobserved factors.

Observed similarities and differences between study populations can be evaluated by calculating population overlap. Where two populations overlap poorly on observed characteristics, the model must extrapolate beyond the range of the observed data and the validity of this extrapolation remains untestable. Moreover, study populations that are very different in terms of observed characteristics may also be more likely to differ in unobserved factors that cannot be adjusted for. By selecting studies with high observed overlap, we aim to select studies that are also most similar in these unobserved characteristics, reducing the risk of bias from unobserved confounding. In this section, we suggest two metrics for evaluating population overlap: Euclidean distance, used previously by Thom et al.\cite{doi:10.1177/0272989X221097081}, which considers only differences in covariate means, and a new measure, the overlap effective sample size, which is based on propensity scores and considers the overlap of the full joint covariate distribution.

While these statistical measures provide an objective assessment of the observed covariate distributions, expert opinion is required to evaluate methodological and clinical similarities that may not be captured in the data, such as trial design, endpoint definitions, and background care. 

\subsubsection{Euclidean distance}
A simple approach for comparing populations is to compare the Euclidean distance between covariate means, as suggested by Thom et al.\cite{doi:10.1177/0272989X221097081}. This requires only aggregate data. 

The distance $D_{jj^{\prime}}$ between two studies $j$ and $j^{\prime}$ is defined as:
\begin{align}
D_{jj^{\prime}} = \sqrt{\sum^L_{l=1}(\bar{x}_{jl} - \bar{x}_{j^{\prime}l})^2}
\end{align}
where $\bar{\mathbf{x}}_j = (\bar{x}_{j1}, \bar{x}_{j2}, \dots, \bar{x}_{jL})$ are vectors of mean covariate values, and $L$ is the total number of covariates. All covariates are first standardised by dividing each by their pooled standard deviation across all studies in the network, so that each covariate contributes equally to the distance. The same standardising SDs are used for all pairwise comparisons, rather than recalculating these within each pair, so that distances between different pairs of studies remain on a common scale.

However, this calculation is based solely on the mean values of the covariates, so it does not capture the variance or the degree of overlap between the full covariate distributions of the two populations, which may differ substantially if trials have different inclusion/exclusion criteria based on covariate thresholds. As a result, two populations may yield a small Euclidean distance based on their means while still having low overlap between them, or vice versa, which may lead to an inaccurate assessment of population similarity. 

\subsubsection{Propensity score overlap}
\label{sec:ps-overlap}
To evaluate the similarity between study populations across their full joint distribution of covariates, we propose a metric based on propensity scores. For studies providing IPD, we use the covariate values for each individual. For studies providing only aggregate data, we first generate the study sample size of pseudo-IPD from a copula constructed from the reported summary statistics, together with assumed forms of the marginal distributions and correlations borrowed from the IPD (in the same manner as \cite{phillippo2020multilevel}). 

For two studies being compared, the IPD and pseudo-IPD are pooled into a single dataset to fit a logistic regression model for study membership. Let $S_i$ indicate which of the two studies individual $i$ belongs to, coded $S_i = 1$ for the first study and $S_i = 0$ for the second. The model gives the probability of belonging to the first study given the individual's vector of covariates $\bm{x}_i$:

\begin{equation}
P(S_i = 1 \mid \bm{x}_i) = \text{expit}\left(\alpha_0 + \bm{x}^T_i \bm{\alpha}_1\right),
\end{equation}

where $\alpha_0$ is an intercept and $\bm{\alpha}_1$ a vector of covariate coefficients.
We then define the propensity score $e(\bm{x}_i)$ using the fitted model as
\begin{equation}
e(\bm{x}_i) = \text{expit}\left(\hat{\alpha}_0 + \bm{x}^T_i \hat{\bm{\alpha}}_1 - \log(n_1) + \log(n_0)\right),
\end{equation}

where $n_1$ and $n_0$ are the numbers of individuals contributed to the pooled dataset by the studies coded $S=1$ and $S=0$ respectively.
We offset the propensity score by the log ratio of the sample sizes so that the covariate distributions of each study population are considered equally: a perfectly balanced covariate distribution should give $e=0.5$ (equally likely to be from either population, ignoring any difference in sample size).

We then assign each individual an overlap weight $w_i$ equal to the probability of belonging to the \emph{opposite} study:
\begin{align}
w_i = 1 - e(\bm{x}_i) \quad \text{if } S_i = 1, \qquad w_i = e(\bm{x}_i) \quad \text{if } S_i = 0
\end{align}
Individuals at the extremes of the covariate distribution receive lower weights and those in the overlap region receive higher weight. When population covariate distributions are similar, propensity scores are closer to 0.5 rather than 0 and 1, indicating a high degree of overlap.

As a summary measure of this overlap, we calculate the Effective Sample Size (ESS) of the overlap population, which we refer to as the overlap ESS,

\begin{align}
ESS = \frac{(\sum^N_{i=1}w_i)^2}{\sum^N_{i=1}w_i^2}
\end{align}
where $N=n_1+n_0$, and express this as a percentage of the original combined sample size:
\begin{align}
ESS\% = \frac{ESS}{N} \times 100.
\end{align}
High overlap ESS\% values indicate a high level of overlap and similarity between the observed covariate distributions of the two populations.

\subsection{Choosing the bridge type and anchor studies}
\label{sec:selecting-practice}
The random baseline bridge allows for unobserved differences between studies, so we prefer it where the data allow, unless there is strong clinical justification for treating a specific pair of studies as exchangeable. Where only a single study informs the reference sub-network $\mathcal{G}_1$, $\tau_\mu$ cannot be estimated and only the fixed baseline bridge is possible. Where both can be fitted, we recommend fitting both, along with different choices of bridging study, as sensitivity analyses (Section~\ref{sec:sensitivity}).

With a fixed baseline bridge, we merge one study from the reference sub-network $\mathcal{G}_1$ and one from the disconnected sub-network $\mathcal{G}_2$ into a single combined study. We choose the pair of studies that are most similar in their observed covariate distributions, measured by the overlap effective sample size, and that also satisfy clinical judgement over their similarity and any potential unmeasured differences.

With a random baseline bridge, we must also decide which disconnected studies in $\mathcal{G}_2$ receive the predictive prior from the baseline synthesis in $\mathcal{G}_1$. Each study that receives it relies on the conditional constancy of absolute effects assumption. Applying the prior to a single anchor study makes this assumption only once, which is more conservative but gives less precise estimates between the disconnected sub-networks. Applying it to several studies gives more precise estimates, because more studies then contribute evidence across the bridge, and random unobserved differences between those studies may partly average out. The cost is that the assumption is made for every one of these studies, giving it more opportunities to be violated.

In practice, the prior should be applied to those disconnected studies for which conditional constancy of absolute effects is judged plausible, using the overlap effective sample size alongside clinical opinion. This way, any resulting gain in precision reflects a judgement of exchangeability.

When the diagnostics are unfavourable with low population overlap on observed covariates or expert concerns about fundamental differences in study design or population, the bridge should be reconsidered or its limitations stated explicitly. In particular, if all candidate study pairs have low overlap effective sample size, support for the conditional constancy of absolute effects assumption may be weak and the bridging approach may be inappropriate. Alternative or additional approaches should then be considered. For example, where treatments in the disconnected sub-networks belong to a shared class, a class effects model \citep{perren2025network} can provide additional connectivity, and this can be combined with a fixed or random baseline bridge in the same model. Both are implemented in \texttt{multinma} \citep{multinma}. Otherwise, results should be interpreted with considerable caution given the risk of bias.

\subsection{Choosing the treatment for baseline synthesis}
\label{sec:baseline-choice}
For a random baseline bridge, we must select a treatment for the Stage 1 baseline synthesis on which the random effect will be placed. Often this will be the network reference treatment or placebo, but it need not be. For simplicity we write the random baseline bridge with the random effect on the network reference treatment. To place it on another treatment $b$, the baseline synthesis in Stage 1 is fitted to $\mu_j + \gamma_b$, the baseline on treatment $b$ in study $j$, and in Stage 2 the predictive prior is placed on $\mu_{j'} + \gamma_b$ for the disconnected studies. This choice depends on whether the relative treatment effects within $\mathcal{G}_1$ are fixed or random. This is separate from the choice between a fixed and a random baseline bridge, which concerns the baselines rather than the relative effects.

With random relative effects, each study's baseline on treatment $b$ is shifted by its own study-specific relative effect $\delta_{j,b}$ rather than the common $\gamma_b$. Heterogeneity in the relative effects then feeds into the spread of the baselines, so $\tau_\mu$, and the uncertainty carried across the bridge, depend on which treatment is chosen. The chosen treatment should then have sufficient data for the random effects distribution to be well estimated: a large number of studies, with few zero event counts. Treatments on which outcomes are expected clinically to be more homogeneous across populations are also preferable, as this makes the conditional constancy of absolute effects assumption more plausible.

With fixed relative effects, the choice of treatment does not matter. Every study in $\mathcal{G}_1$ has a baseline on every treatment, whether or not it has an arm on that treatment, since each arm is modelled as the baseline plus a relative effect. Moving the baseline synthesis from the network reference to treatment $b$ therefore adds the same $\gamma_b$ to every study's baseline. The mean moves by $\gamma_b$, but the spread between studies, and so $\tau_\mu$, stays the same. The predictive distribution has the same shape and is simply shifted. All studies in $\mathcal{G}_1$ inform the baseline synthesis whichever treatment is chosen, so the treatment can be picked for ease of interpretation, such as the network reference or the treatment most clinically comparable to the disconnected comparator.

\subsection{Assessing assumptions}
\label{sec:assumptions}
ML-NMR with bridging relies on the usual assumption of conditional constancy of relative effects within the connected sub-networks, and on conditional constancy of absolute effects across each bridge. The latter cannot be tested directly. We describe how the assumptions within the reconnected network can be assessed as usual, how predictive performance can check the outcome model on which the adjustment relies, how the between-study baseline standard deviation from a random baseline bridge quantifies residual variation between studies, and how sensitivity analyses show how far results depend on the bridging choices. The population overlap and predictive performance measures are implemented in \texttt{multinma} \citep{multinma}.

\subsubsection{Assumptions across the reconnected network}
\label{sec:connected-assumptions}
Bridging introduces the conditional constancy of absolute effects assumption, but it does not replace the assumptions that any ML-NMR already makes across the reconnected network, and these should be assessed as usual. Conditional constancy of relative effects is assumed across the reconnected network, which requires all effect modifiers to be balanced or adjusted for. This assumption should be assessed by examining between-study heterogeneity in relative treatment effects and, where closed loops of evidence exist, consistency between direct and indirect evidence \citep{phillippo2023validating}. Any additional assumptions used to help estimate or identify interactions (e.g.\ a shared effect modifier assumption) should be justified on clinical grounds and may be relaxed where data allow (even one covariate at a time) \citep{phillippo2023validating}. We do not restate the methods for assessing these here, as they are common to standard ML-NMR and are described in detail elsewhere \citep{phillippo2023validating}. 

The remainder of this section concerns assessing the additional assumption specific to bridging.

\subsubsection{Assessing predictive performance}
\label{sec:predictive}
We assess how well the outcome model predicts absolute outcomes in the studies providing IPD. This checks whether the observed covariates are informative about absolute outcomes and whether the outcome model is adequately specified, which the adjustment underlying conditional constancy of absolute effects relies on. However, this is not a direct test of the conditional constancy of absolute effects assumption, which concerns differences between study populations rather than between individuals.

Cross-validation to assess predictive performance is recommended in NICE DSU TSD18 \citep{phillippo2016nice}. We use leave-one-out cross-validation (LOO-CV), which estimates expected out-of-sample predictive accuracy by leaving out each observation in turn and evaluating the predicted outcome at each held-out point \citep{vehtari2017practical}. We use the Pareto-smoothed importance sampling (PSIS) approximation to avoid refitting the model for each observation left out \citep{vehtari2017practical}.

The choice of predictive performance measure depends on the outcome type. For continuous outcomes, a cross-validated $R^2$ can be interpreted as the proportion of variance explained. For binary and ordered categorical outcomes, the cross-validated Brier score and balanced accuracy may be used \citep{loo}. The Brier score is the mean squared difference between each individual's predicted probability and their observed 0/1 outcome. It lies between 0 and 1, with smaller values indicating better prediction, and depends on how common the outcome is as well as on how well the model predicts it. Balanced accuracy is the average of sensitivity and specificity when predicted probabilities are classified at 0.5. It is 0.5 for a model that predicts the same class for everyone, with larger values indicating better prediction. The c-statistic, the probability that a randomly chosen individual who achieves the outcome has a higher predicted probability than one who does not, is less affected by how common the outcome is, and is 0.5 for a model that cannot distinguish between individuals. For survival outcomes, the cross-validated Brier score or concordance index at clinically relevant time points may be used, accounting for censoring \citep{graf1999assessment}.

Because we assess predictive performance at the individual level, this requires IPD from at least one study, which ML-NMR already relies on to estimate the relationships between covariates and outcomes. What matters is the absolute predictive performance of the adjusted model, rather than its improvement over an unadjusted model. An unadjusted model can still serve as a reference point, but differences in Brier score between the two should be interpreted with care, since the Brier score will be low for any model when the outcome is rare. Measures from the prediction modelling literature, such as the c-statistic, are designed to be read on an absolute scale \citep{steyerberg2010assessing}. All of these measures are calculated within the IPD studies, so they cannot rule out between-study confounding or the influence of unobserved study-level factors.

\subsubsection{Heterogeneity in baseline risk}
\label{sec:baseline-het}
The between-study standard deviation $\tau_\mu$ quantifies the amount of residual variation due to unobserved differences between studies. $\tau_\mu$ is on the scale of the linear predictor, and should be judged relative to the magnitude of the treatment effects. A small $\tau_\mu$ gives a narrow predictive distribution and greater confidence that the study baselines are similar enough to consider exchangeable, whereas a large $\tau_\mu$ signals substantial variation due to unobserved factors and weakens the exchangeability assumption that the bridge relies on.

A large $\tau_\mu$ can arise in two ways, distinguished by comparing its prior and posterior from Stage 1 of the random baseline bridge process. If it is precisely estimated, with a posterior that has concentrated and moved away from the prior, the between-study variation is dominated by the data: the adjusted study baselines differ, reflecting the presence of unobserved variation between studies. If it is large but imprecisely estimated, with a posterior close to the prior, the value is driven by weak identification rather than true between-study variation, usually because few or small studies inform the synthesis. This does not mean that unobserved variation between studies is absent. An informative prior for $\tau_\mu$ may then be needed, based on clinical judgement or on between-study variation in baseline risk estimated in previous meta-analyses of the same treatment and condition, or a fixed baseline bridge may be considered instead.

\subsection{Sensitivity analysis across bridging strategies}
\label{sec:sensitivity}
Bridging can be specified in several ways, and these choices may affect the results. We therefore recommend fitting a set of bridging models rather than a single one, restricted to choices that could reasonably be justified by the available evidence and clinical judgement. Depending on the data available, these may include:

\begin{enumerate}
\item a random baseline bridge, applying the predictive prior at Stage 2 to a single anchor study versus multiple studies
\item fixed baseline bridges formed by anchoring via different pairs of studies.
\item a comparison between the random baseline bridge and the fixed baseline bridge, using the same bridging studies.
\end{enumerate}

These analyses do not test the bridging assumptions, since every model relies on conditional constancy of absolute effects. Instead, they show how far the results, and the decisions they inform, depend on how the bridge is specified. Where conclusions are unchanged across plausible bridging models, results are robust to choice of bridging method. Where they change, this should be reported rather than resolved by presenting a single model.

\section{Case study: Plaque Psoriasis}

\begin{figure}[!h] 
  \centering 
  \includegraphics[width=0.8\linewidth]{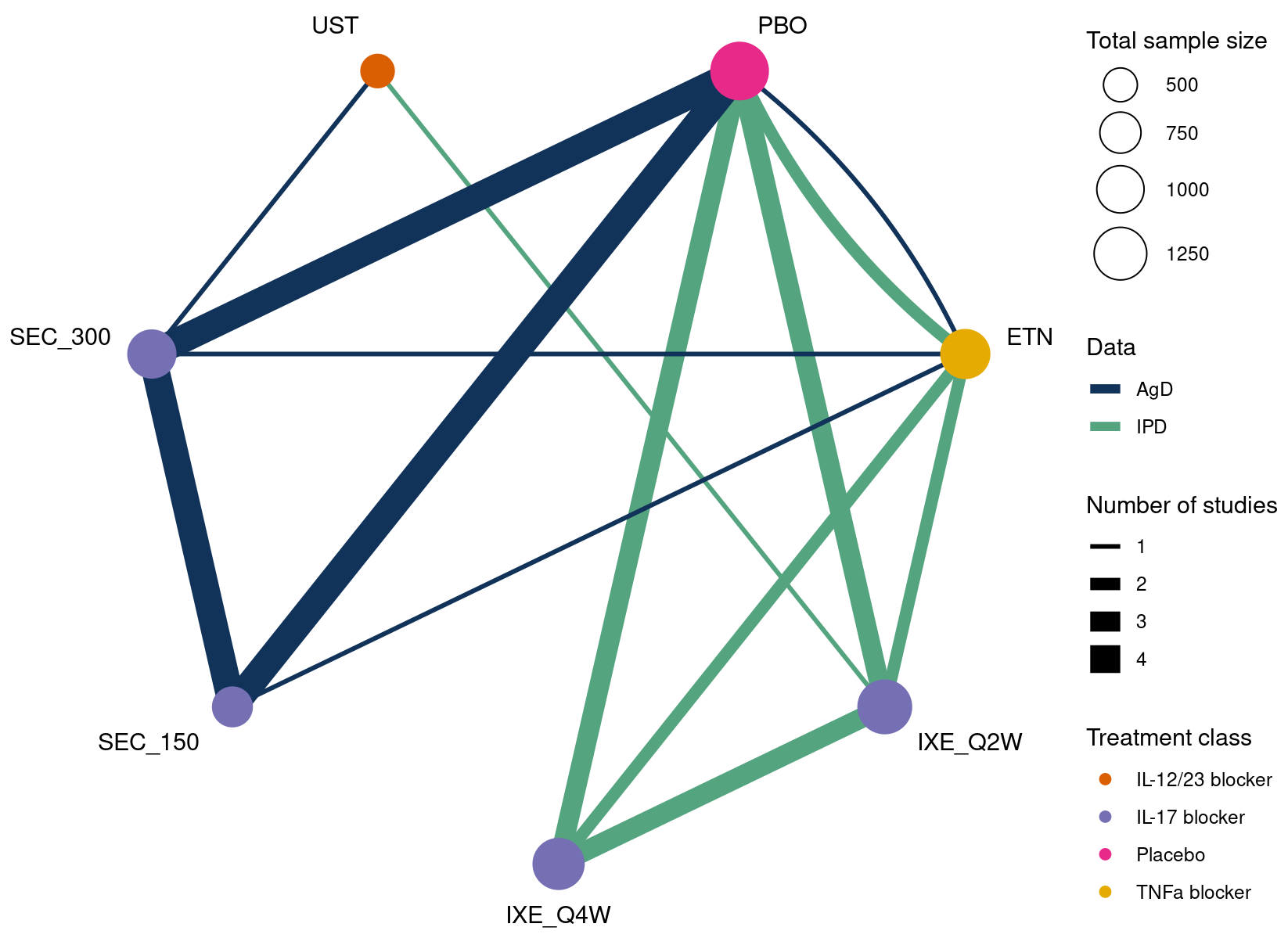}
  \caption{Network of studies comparing treatments for moderate-to-severe plaque psoriasis. PBO, placebo; IXE, ixekizumab; SEC, secukinumab; ETN, etanercept; UST, ustekinumab. IXE and SEC were each investigated with 2 different dosing regimens.}
  \label{fig:Full network}
\end{figure}

We illustrate the methods with a case study network of 6 active treatments and placebo for the treatment of moderate-to-severe plaque psoriasis, previously analysed by Phillippo et al. \cite{phillippo2023validating}. The data are taken from a previous systematic review \cite{warren2018matching} which are synthetic IPD generated to resemble the original trials rather than the original patient-level data. In this network, shown in Figure \ref{fig:Full network} and Table \ref{table:Full network studies}, we have five studies from which AgD were available (CLEAR, ERASURE, FEATURE, FIXTURE, and JUNCTURE), and four studies from which IPD were available (IXORA-S, UNCOVER-1, UNCOVER-2, and UNCOVER-3). Outcomes of interest include success/failure to achieve at least 75\%, 90\% or 100\% improvement on the Psoriasis Area and Severity Index (PASI) scale at 12 weeks compared to baseline, denoted PASI 75, PASI 90, and PASI 100, respectively. The covariates available across the studies included duration of psoriasis, previous systemic treatment, body surface area affected, weight, age, sex, and psoriatic arthritis. These variables were previously identified by clinical experts as the primary prognostic and effect modifying factors for this condition. This connected network forms the ``gold standard'' fully-connected analysis. We now artificially disconnect this network to demonstrate and assess the performance of different reconnection methods.

\subsection{Disconnected network}
\begin{figure}[!h]
  \centering
  \includegraphics[width=0.8\linewidth]{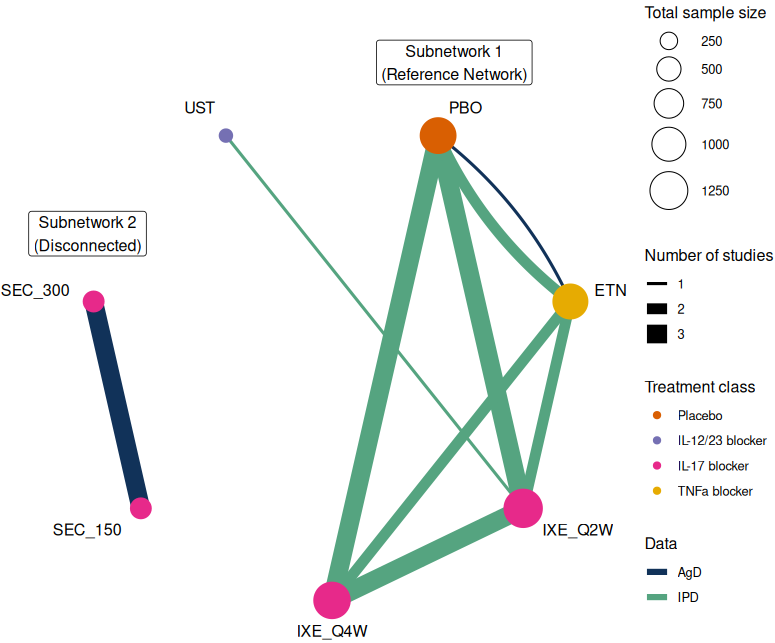}
  \caption{Disconnected network of studies comparing treatments for moderate-to-severe plaque psoriasis. PBO, placebo; IXE, ixekizumab; SEC, secukinumab; ETN, etanercept; UST, ustekinumab. IXE and SEC were each investigated with 2 different dosing regimens.}
  \label{fig:Disconnected_network}
\end{figure}

We create a disconnected network by removing the CLEAR study, removing the placebo arms from the ERASURE, FEATURE, and JUNCTURE studies, and removing the Secukinumab 150 mg and Secukinumab 300 mg arms from the FIXTURE study. These particular arms were selected for removal because they represent one of several possible ways to achieve the minimum amount of data removal necessary to create a disconnected network. The resulting disconnected network (Figure \ref{fig:Disconnected_network}) contains two sub-networks. Sub-network 2 contains studies comparing different doses of Secukinumab, 150mg and 300mg. Sub-network 1 contains studies comparing all other treatments. We are then faced with the challenge of wanting to make valid comparisons between treatments across these two sub-networks. 

All analyses were performed using R version 4.6.1 \cite{Rcore2020} and the \texttt{multinma} package \cite{multinma}, which estimates models using Markov chain Monte Carlo (MCMC) simulations in Stan \cite{Stan2023}. A worked example of the bridging models in the case study is provided as a \texttt{multinma} vignette (\url{https://dmphillippo.github.io/multinma/articles/example_disconnected_psoriasis.html}), and the full code to reproduce all analyses in this paper is available at \url{https://github.com/sjperren/ML-NMR-B}.

We illustrate the different bridging methods, first fitting the random baseline bridge model with the baseline predictive prior in Stage 2 assigned to the most similar disconnected study based on overlap ESS\% (Random (1P)), and secondly to all three disconnected studies (Random (3P)). We then fit the internal fixed baseline bridge model with the highest and lowest matched overlap ESS\% studies, and also the external fixed baseline bridge model with observational studies PROSPECT and Chiricozzi 2019 that both observe secukinumab 300mg (Table~\ref{table:external studies}). The lower-overlap internal bridge and the external bridges are included to illustrate how the diagnostics behave, rather than as choices we would recommend in practice (Section~\ref{sec:sensitivity}).

We fit an ordered probit model for the three PASI thresholds (PASI75, PASI90, PASI100), with a common set of cut-points. In the covariate-adjusted model (ML-NMR), baseline PASI, age, sex, duration of psoriasis, previous systemic treatment, body surface area, weight, and psoriatic arthritis entered as prognostic main effects. Duration of psoriasis, previous systemic treatment, body surface area, weight, and psoriatic arthritis, pre-specified as effect modifiers, additionally entered as treatment-by-covariate interactions. We compare this against an unadjusted model (NMA) with no covariate terms, which bridges the sub-networks under unconditional constancy of absolute effects. Comparing the two shows what covariate adjustment adds to the bridged estimates. Both the ML-NMR and NMA models use fixed (common) treatment effects, consistent with previous analyses of this network, in which residual heterogeneity was small once covariates were adjusted for \citep{phillippo2023validating}.

We assign vague normal prior distributions with a mean of 0 and a standard deviation of 10 to each treatment effect $\gamma_k$, baselines $\mu_j$ and regression coefficients. We compare the treatment effect estimates from different bridging methods to the ML-NMR results from the gold standard fully-connected network. For the random baseline bridges, the between-study baseline standard deviation $\tau_\mu$ is given a vague $\textrm{half-N}(0, 5^2)$ prior distribution. All models had $\hat{R} \leq 1.01$ and effective sample sizes above 400 for all parameters \citep{vehtari2021rank}.

\subsection{Population Comparison}
We first assess the population comparisons between sub-networks. We choose placebo as the network reference as it has the largest amount of data and sits at the centre of the largest connected part of the network.

\begin{table}[h]
\centering
\renewcommand{\arraystretch}{1.3}
\begin{tabular}{c | l | c c c | c c} 
  \hline
  & & \multicolumn{3}{c}{Sub-network 2} & \multicolumn{2}{c}{External Studies} \\ 
  \cline{3-7}
  & & ERASURE & FEATURE & JUNCTURE & Chiricozzi & PROSPECT \\ 
  \hline
  
  \multirow{5}{*}{\rotatebox[origin=c]{90}{Sub-network 1}}
  & FIXTURE   & 96.53\% & 88.44\% & 85.48\% & 69.78\% & 75.46\% \\ 
  & IXORA-S   & 86.38\% & 87.02\% & 74.01\% & 77.07\% & 88.77\% \\
  & UNCOVER-1 & 94.68\% & 95.48\% & 96.10\% & 68.84\% & 86.46\% \\
  & UNCOVER-2 & 95.49\% & 96.79\% & 97.26\% & 69.10\% & 84.47\% \\
  & UNCOVER-3 & 97.42\% & 95.01\% & 96.73\% & 66.65\% & 80.60\% \\
  \hline
\end{tabular}

\caption{Overlap between study populations, as measured by percentage overlap ESS relative to the original combined sample size in each pair of studies, grouped by study type.}
\label{tab:propensity_scores}
\end{table}

Table \ref{tab:propensity_scores} shows the observed covariate overlap across sub-networks and external studies. All three UNCOVER studies show consistently high overlap ESS\% with all studies in sub-network 2 (94.68\% to 97.42\%), indicating strong overlap of observed covariates. This lends support to the assumption of conditional constancy of absolute effects between these studies, although it also requires that the studies are similar in unmeasured factors, which may not be the case. FIXTURE also demonstrates good overlap with ERASURE (96.53\%). In contrast, the IXORA-S trial shows moderate overlap with JUNCTURE (74.01\%), indicating greater population differences.

The external studies show lower overlap with all sub-network 1 studies. Overlap ESS\% values for Chiricozzi are the lowest comparisons against all studies (66.65\%--77.07\%), while PROSPECT comparisons remain moderate (75.46\%--88.77\%). This is primarily driven by large differences in body surface area and baseline PASI score between the external observational populations and the clinical trial populations in sub-network 1.
In this example, for a fixed internal bridge, ERASURE paired with UNCOVER-3 is the most supported candidate based on covariate overlap (97.42\%) and JUNCTURE paired with IXORA-S has the least covariate overlap (74.01\%). For the external bridge, both Chiricozzi 2019 and PROSPECT demonstrate their highest overlap ESS\% when paired with IXORA-S (77.07\% and 88.77\% respectively), making IXORA-S the most plausible anchor study for external bridging. However, results from any external bridge should be interpreted with caution given the population dissimilarity between the external observational populations and the randomised studies.

\subsection{Predictive Performance and Cross-Validation}

We assessed how well the adjusted (ML-NMR) and unadjusted (NMA) models predict outcomes in the IPD studies (4 studies, 4,114 individuals). For each threshold (PASI75, PASI90, PASI100), the outcome is whether an individual achieved at least that level of improvement, taken from the ordered categorical model. The prediction modelling literature recommends looking at several measures rather than relying on one \citep{steyerberg2010assessing}, so we report the Brier score, balanced accuracy and a stratified c-statistic as an illustration.

The Brier score and balanced accuracy were cross-validated using PSIS-LOO \citep{vehtari2017practical}, calculated with \texttt{loo\_predictive\_metric()} from the \texttt{loo} package \citep{loo}. Pareto $\hat{k}$ diagnostics were below 0.7 for all individuals in both models, indicating the PSIS-LOO approximation was reliable.

The c-statistic was calculated with \texttt{survival::concordance()} from each individual's posterior mean predicted probability, stratified by study and treatment, so that only individuals in the same study arm are compared. This means the model gets no credit for knowing what treatment and study an individual is in, only for how well the covariates rank individual risks. The unadjusted model gives everyone in a study arm the same prediction, so it scores 0.5.

\begin{table}[ht]
\centering
\caption{Predictive performance by PASI threshold in the IPD studies. The Brier score and balanced accuracy are LOO cross-validated; the c-statistic is stratified by study arm. Standard errors in brackets.}
\label{tab:cv_metrics}
\small
\begin{tabular}{lcccccc}
\hline
& \multicolumn{3}{c}{Adjusted (ML-NMR)} & \multicolumn{3}{c}{Unadjusted (NMA)} \\
& & Balanced & & & Balanced & \\
Threshold & Brier & accuracy & c-statistic & Brier & accuracy & c-statistic \\
\hline
PASI75  & 0.127 (0.004) & 0.797 (0.004) & 0.604 (0.013) & 0.129 (0.003) & 0.789 (0.004) & 0.500 \\
PASI90  & 0.165 (0.003) & 0.764 (0.005) & 0.614 (0.011) & 0.170 (0.003) & 0.761 (0.005) & 0.500 \\
PASI100 & 0.149 (0.003) & 0.517 (0.002) & 0.596 (0.011) & 0.152 (0.003) & 0.500 (0.000) & 0.500 \\
\hline
\end{tabular}
\end{table}

Table~\ref{tab:cv_metrics} shows the adjusted model had a c-statistic of 0.596 to 0.614 across thresholds, compared with 0.5 for the unadjusted model. Within a study arm, the adjusted model gives a modest improvement in ranking individual risks. The adjusted model had a slightly lower Brier score and slightly higher balanced accuracy than the unadjusted model.

As we use synthetic IPD, these results reflect the covariate-outcome relationships in the simulated data. We return to what this predictive value does and does not imply in the Discussion (Section~\ref{sec:discussion}).

\subsection{Random baseline bridging}

\subsubsection{Stage 1: Baseline synthesis}
We fit a baseline synthesis model, with the random effect on the baselines of sub-network 1, in order to estimate a predictive distribution for the baseline in a new study. We place the random effect on placebo, the network reference treatment. Since the relative effects are fixed, this choice does not affect $\tau_\mu$ or the shape of the predictive distribution (Section~\ref{sec:baseline-choice}), so we use placebo for ease of interpretation.

\begin{table}[ht]
\centering
\begin{tabular}{c | l | c c c c c}
  \hline
  & Parameter & Mean & SD & 2.5\% & 50\% & 97.5\% \\
  \hline
  \multirow{3}{*}{\rotatebox[origin=c]{90}{Baseline}}
  & Predictive distribution $\mu_\mathrm{new}$ & -1.637 & 0.159 & -1.953 & -1.638 & -1.314 \\
  & Mean study baseline $m_\mu$ & -1.637 & 0.088 & -1.810 & -1.636 & -1.464 \\
  & Between-study SD $\tau_\mu$ & 0.115 & 0.077 & 0.029 & 0.096 & 0.323 \\
  \hline
\end{tabular}
\caption{Posterior summaries for the study baseline parameters estimated from the baseline synthesis model on placebo in sub-network 1.}
\label{tab:baseline_results}
\end{table}

Table \ref{tab:baseline_results} presents the posterior summaries from the baseline synthesis model. All baseline parameters are reported on the latent probit scale on which the model is fitted, so a value $z$ corresponds to a placebo event probability of $\Phi(z)$ at the average covariate values. The mean study baseline was estimated at $-1.637$ (95\% CrI: $-1.810$ to $-1.464$). The between-study standard deviation of the study baselines was estimated at $0.115$ (95\% CrI: $0.029$ to $0.323$), indicating relatively small heterogeneity in baseline risk across studies. This posterior is well away from its $\textrm{half-N}(0, 5^2)$ prior, so $\tau_\mu$ is informed by the data rather than weakly identified. This suggests low to moderate heterogeneity between study baselines, so it may be reasonable to use the predictive distribution to supply the baselines across the bridge. The predictive distribution for a new study baseline has a posterior mean of $-1.637$ (95\% CrI: $-1.953$ to $-1.314$), corresponding on the outcome scale to an average placebo PASI75 event probability of 0.05, with a 95\% predictive interval from 0.03 to 0.09. For use as the Stage 2 prior, the posterior predictive draws of $\mu_\mathrm{new}$ were approximated by a Student's $t$ distribution with location $-1.637$, scale $0.116$ and $4.16$ degrees of freedom (Figure~\ref{fig:baseline_t_fit}).

\subsubsection{Stage 2: Baseline prior assignment}
We then assign the predictive baseline distribution as an informative prior to the study baselines in sub-network 2. Which disconnected studies receive this prior depends on how plausible conditional constancy of absolute effects is judged to be for each. Here the strong covariate overlap across sub-network 2 (Table~\ref{tab:propensity_scores}) supports applying the predictive baseline distribution to all three disconnected studies, ERASURE, FEATURE, and JUNCTURE. 

To explore the impact of the number of studies the predictive prior is applied to, we also applied it to a single study only, ERASURE, which has the strongest observed covariate overlap between sub-networks.

Finally, we fitted the Stage 2 ML-NMR and unadjusted NMA models to the disconnected network under both predictive prior assignment strategies.

\subsection{Fixed baseline bridging}
\subsubsection{Internal studies}
To implement the internal fixed baseline method, we consider two bridge pairings to illustrate the impact of covariate overlap on the resulting estimates. First, the UNCOVER-3 and ERASURE studies were combined into a single four-arm study and renamed UNCOVER-3/ERASURE. This pair was selected as the strongest internal bridge candidate due to their high overlap ESS\% of 97.42\%, indicating strong covariate overlap. Second, to provide a comparison under lower overlap, we also implemented a bridge combining JUNCTURE and IXORA-S, which had a lower overlap ESS\% of 74.01\%. Comparing these two bridges allows us to assess the sensitivity of results to the choice of anchor study. 

\subsubsection{External/control studies}
We created two separate models to reconnect the network using the Chiricozzi 2019 and PROSPECT studies. Both external studies were combined with IXORA-S, as it demonstrated the highest overlap ESS\% among all sub-network 1 studies for both external populations (77.07\% for Chiricozzi 2019 and 88.77\% for PROSPECT), treating each as an additional treatment arm of that study. We ran separate analyses for each of these newly connected networks. 

\subsection{Results}
\begin{figure}[htbp] 
    \centering
    \includegraphics[width=\textwidth]{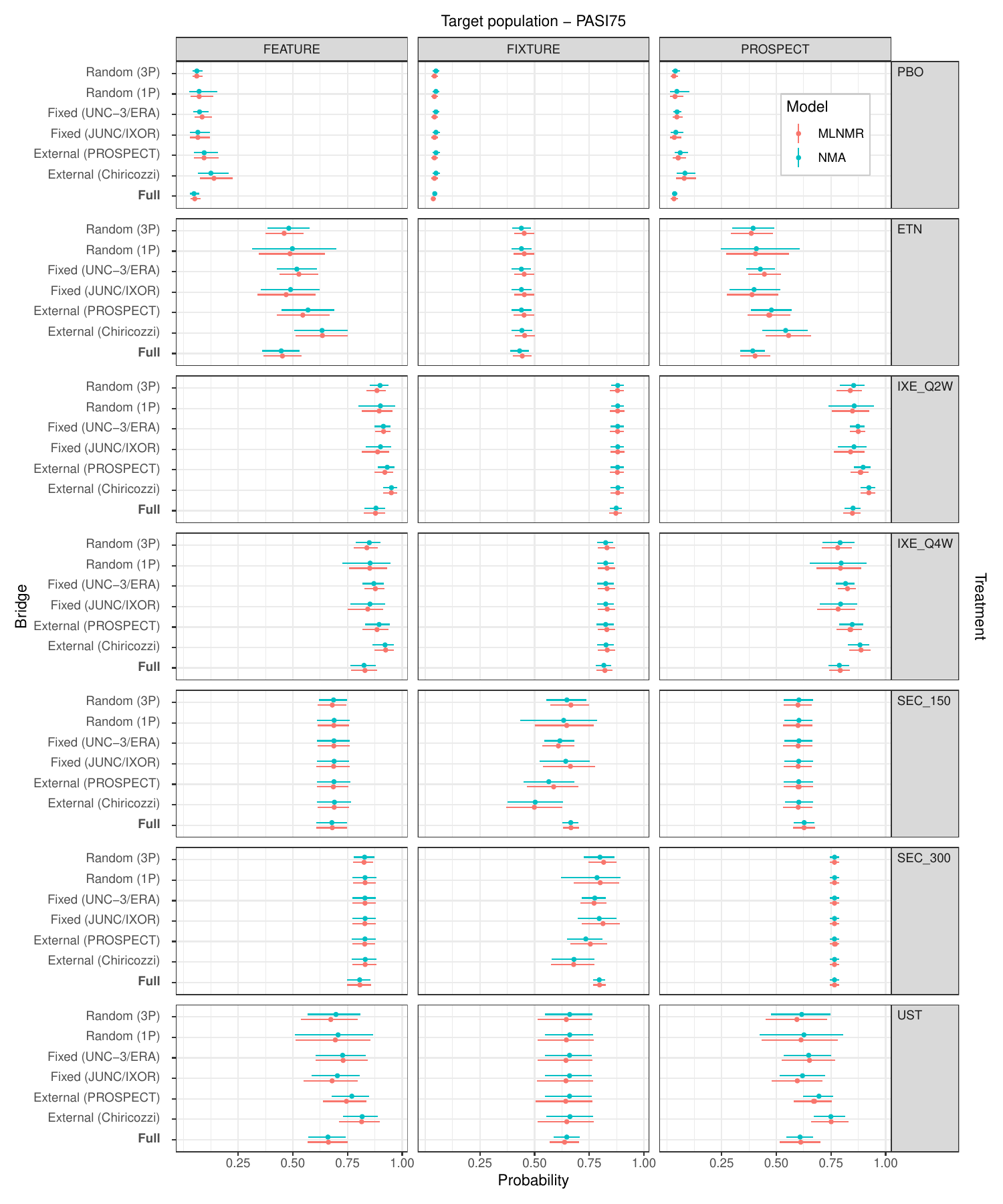}
    \caption{Estimated population-average probabilities of achieving at least PASI75 in the FEATURE, FIXTURE, and PROSPECT study populations. Results are shown by treatment and bridging method, with comparisons to the fully connected network. For each scenario, estimates from the covariate-adjusted model (ML-NMR) and the unadjusted model (NMA) are presented.}
    \label{fig:Probability_PASI75}
\end{figure}

\begin{figure}[htbp] 
    \centering
    \includegraphics[width=\textwidth]{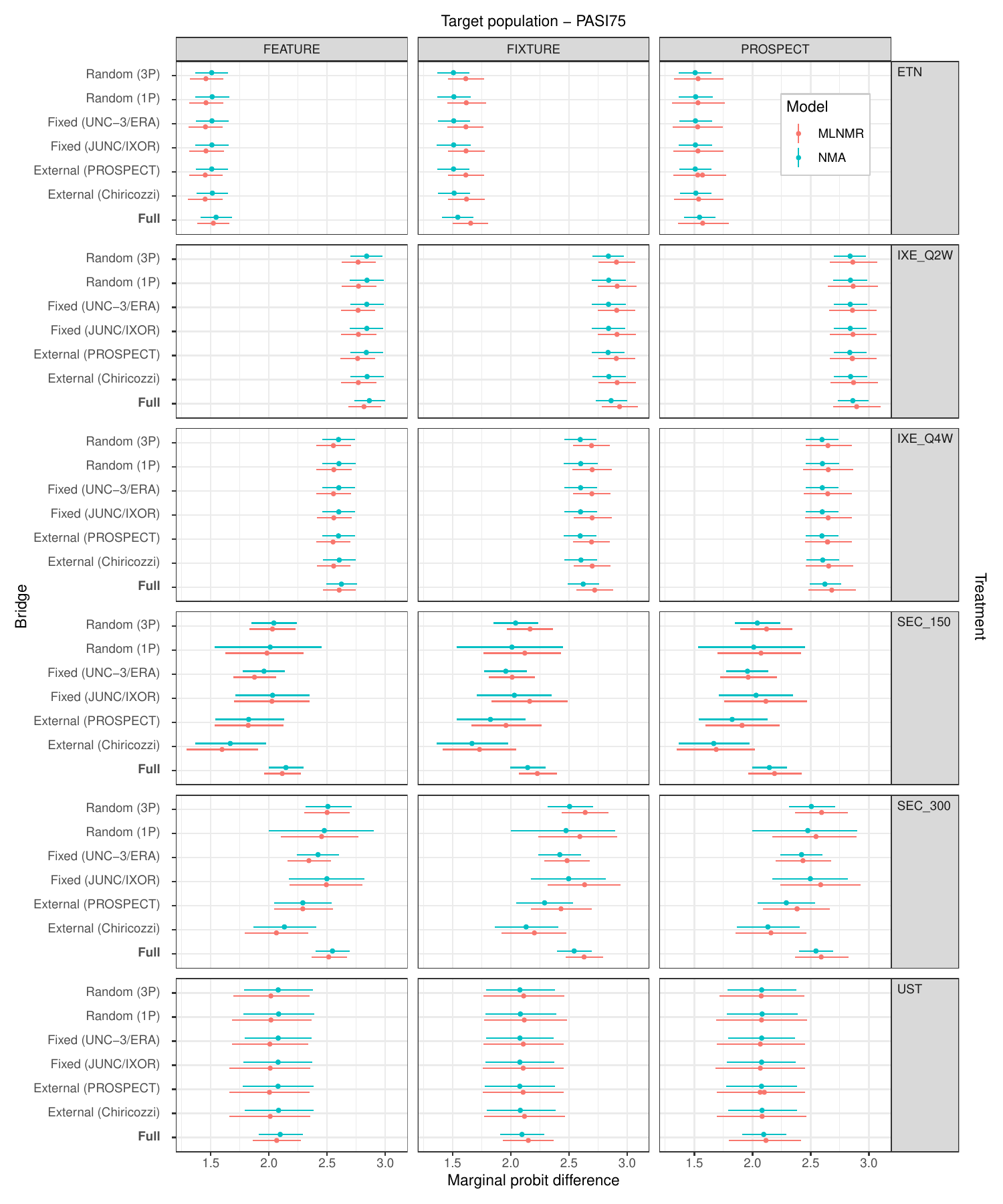}
    \caption{Estimated population-average relative effects of each treatment versus placebo (PBO) on the probit scale for PASI75, in the FEATURE, FIXTURE and PROSPECT populations. Results are shown by bridging method and compared with the fully connected network (Full), for the covariate-adjusted (ML-NMR) and unadjusted (NMA) models. Points are posterior means with 95\% credible intervals.}
    \label{fig:Probit - PASI75}
\end{figure}

Figure~\ref{fig:Probability_PASI75} displays the estimated probability of achieving PASI75 and Figure~\ref{fig:Probit - PASI75} displays the relative treatment effects versus placebo as probit differences, with the corresponding numerical estimates given in Appendix Tables~\ref{tab:population_model_adjusted} and \ref{tab:probit_results}. For ease of comparison, we focus on three representative populations: FEATURE (a disconnected AgD study in sub-network 2), FIXTURE (a connected AgD study in sub-network 1), and PROSPECT (an external AgD study where outcomes were predicted using the model). The relative effects of etanercept, ixekizumab and ustekinumab are estimated within sub-network 1, whereas those of secukinumab rely on the bridge. The absolute and relative effects show the same pattern, so we discuss them together. Results for PASI90 and PASI100 are given in the Appendix (Figures~\ref{fig:Probability_PASI90}, \ref{fig:Probability_PASI100}, \ref{fig:Probit_PASI90} and \ref{fig:Probit_PASI100}) and show the same pattern as PASI75.

\subsubsection{Comparisons not requiring a bridge}
For treatments and target populations observed within a sub-network (i.e.\ secukinumab 150 mg and 300 mg in the FEATURE and PROSPECT populations, and placebo, etanercept, ixekizumab Q2W and Q4W, and ustekinumab in the FIXTURE population), estimates are nearly identical across all methods because these treatments are already connected within the same sub-network as these populations. Likewise, the relative effects of etanercept, ixekizumab and ustekinumab versus placebo do not depend on the bridge in any population. In these cases the choice of bridging strategy has no impact.

\subsubsection{ML-NMR versus NMA}
Predicted probabilities and relative effects agree between the ML-NMR and NMA models across all target populations and bridging strategies. This is expected because in this example the distribution of effect modifiers is similar between studies, so population adjustment changes little and the two models agree regardless of the bridge's validity. With greater imbalance in effect modifiers, or in prognostic factors between the bridged studies, the two would be expected to differ.

\subsubsection{Random baseline bridges}
Random (1P) and Random (3P) give similar point estimates but differ in precision. Applying the predictive distribution to all three disconnected studies (Random (3P)) gives narrower credible intervals for the bridged secukinumab comparisons than applying it to a single study (Random (1P)), closer to those of the fully connected network. This is not because the relative effects within any study are estimated more precisely, but because more study baselines are judged exchangeable under conditional constancy of absolute effects, so more studies contribute evidence on the secukinumab-versus-placebo contrast. Whether this reflects appropriate borrowing or overconfidence depends on the validity of the assumptions for each study where the baseline is shared, and so it is vital to assess this drawing on expert clinical knowledge of those populations and any measured or unmeasured differences between them. Of all the bridging methods, Random (3P) produced estimates most consistent with the fully connected network.

\subsubsection{Impact of overlap ESS}
The internal fixed baseline bridge using the lower overlap ESS pairing (Fixed (JUNC/IXOR), overlap ESS\% = 74.01) produces estimates close to the fully connected network across all bridged comparisons, with wider credible intervals. The higher overlap ESS pairing (Fixed (UNC-3/ERA), overlap ESS\% = 97.42) gives narrower credible intervals but estimates further from the fully connected network. Its greater precision arises because UNCOVER-3 is larger and gives a more precise estimate of the baseline than IXORA-S, and because the greater overlap means less extrapolation uncertainty. It may seem surprising that the lower-overlap pairing performs better than the high-overlap one. However, both bridges can only adjust for the observed covariates, and differences in unobserved covariates can introduce bias. The shift in the UNC-3/ERA estimates suggests that UNCOVER-3 and ERASURE differ on unobserved factors despite their high observed overlap, and the narrower credible intervals of this bridge make the difference more apparent.

In contrast, the external bridges differ more from the fully connected results, particularly when using Chiricozzi 2019, where credible intervals show limited overlap with the gold standard full network results. This is the result of a failure of the conditional constancy of absolute effects assumption, likely due to unobserved differences between the Chiricozzi population and the network anchor study IXORA-S. The moderate overlap ESS\% (77.07) does not cause this difference directly, since the observed covariates are adjusted for, but it is a warning sign. Reduced overlap on observed characteristics makes it more likely that the populations also differ on unobserved factors that cannot be adjusted for, and forces the outcome model to extrapolate further. PROSPECT supports this. It has a higher overlap ESS\% (88.77) with IXORA-S, and its bridge is closer to the fully connected results, consistent with its population also differing less on unobserved factors.

These examples demonstrate important considerations for interpreting overlap ESS\%. Because bias depends more strongly on unobserved rather than observed imbalance, a low overlap ESS\% on the adjusted covariates does not by itself imply biased estimates. Furthermore, a high overlap ESS\% does not guarantee unbiased estimates, since it speaks only to the observed covariates and says nothing about unobserved ones. Overlap ESS\% should therefore be considered as a marker of how far the adjustment must extrapolate and a prompt to consider unobserved differences, not as a direct measure of bias.

\section{Discussion}
\label{sec:discussion}
In this paper, we have described ML-NMR-B, a general framework for applying ML-NMR to disconnected networks of evidence and single arm studies. We demonstrated this framework using a case study of treatments for plaque psoriasis, exploring two methods, the fixed and random baseline bridge. Our results highlight the sensitivity of estimates to the choice of bridging study. Because the observed covariates are adjusted for, differences from the fully connected gold standard most likely reflect unobserved differences between the bridged populations, with low overlap on observed covariates serving as a warning sign that such differences may be present.

For fixed versus random baseline bridging, the difference lies in what is assumed about heterogeneity in baseline risk. The random baseline bridge assumes that the adjusted baselines of all studies in the bridge are exchangeable, and carries the residual between-study variation forward as additional uncertainty through the predictive distribution. The fixed baseline bridge assumes that the adjusted baselines of the two studies forming the bridge are identical, and incorporates no such additional uncertainty. We therefore recommend the random baseline bridge where sufficient data are available, unless clinical expertise strongly suggests otherwise. Unlike the fixed baseline bridge, it allows for unobserved differences between studies, which we expect to be present to some degree in almost all cases. Sensitivity analyses to a range of different plausible bridging strategies are recommended.

For random baseline bridge models, an important decision is whether to apply the predictive prior distribution to all disconnected studies or to restrict it to a single anchor study. Our results demonstrate that applying the predictive prior to multiple disconnected studies results in a notable increase in precision for the treatment effect estimates. This higher precision occurs because a larger number of adjusted study baselines are considered exchangeable under the conditional constancy of absolute effects assumption. However, it is currently unclear which of these approaches provides the most appropriate representation of uncertainty. The single study anchor method may be more conservative but may result in overly imprecise estimates, whereas applying the predictive prior distribution to all studies could give more opportunities for random violations of the conditional constancy of absolute effects assumption to average out---and also gives more opportunities for this assumption to be violated. We suggest that a principled approach is taken, whereby studies are only selected to be included in the bridge if they are deemed sufficiently similar, based on observed overlap and clinical judgement (including of unobserved differences). Ultimately, further research with simulation studies is required to evaluate the bias and coverage of these different bridging strategies and to determine how they perform under various realistic scenarios and failures of assumptions.

Our random baseline bridge is closely related to existing baseline-exchangeability methods \citep{beliveau2017network, doi:10.1177/0272989X221097081}, differing chiefly in the use of IPD adjustment and in its two-stage construction. Béliveau et al. \citep{beliveau2017network} assume the study-specific intercepts of all studies are exchangeable and drawn from a common normal distribution to restore connectivity. This is, in effect, a one-stage random baseline bridge applied without any covariate adjustment. Thom et al. \citep{doi:10.1177/0272989X221097081} use a similar baseline model in an aggregate-data setting, but attempt to make exchangeability more plausible through aggregate-level matching, selecting the connected study whose reported mean covariate values are most similar to those for the disconnected study. Neither approach adjusts for covariates at the individual level. Béliveau et al. therefore require unconditional constancy of absolute effects, that unadjusted baselines are exchangeable across studies regardless of population differences. Thom et al.'s matching partly relaxes this by pairing studies with similar reported covariate means, but it balances populations only approximately and only on those means, rather than adjusting for differences at the individual level. Both therefore rest on stronger assumptions than the conditional constancy of absolute effects our approach relies on, and Béliveau et al. show that performance deteriorates when disconnected sub-networks differ in baseline risk, since imbalance in prognostic factors is not accounted for. Our use of ML-NMR weakens this requirement by adjusting for observed prognostic factors and effect modifiers before the baselines are assumed exchangeable.

Recently, multilevel unanchored meta-regression (ML-UMR) \cite{chandler2026anchors} has been developed by Chandler et al. to handle comparisons of single-arm studies. Although this method has the advantage of working within the ML-NMR framework, it has some limitations and stronger assumptions compared to our ML-NMR-B. Firstly, it handles all data as independent arms and disregards randomisation within any randomised studies included, and is therefore inappropriate when any randomised evidence is present. While ML-UMR assumes conditional constancy of absolute effects across all study arms, ML-NMR-B only makes this assumption across the bridge; within each connected sub-network relative effects are estimated under conditional constancy of relative effects, maintaining randomisation. Secondly, because ML-UMR models absolute effects directly rather than estimating relative effects it has to predict absolute outcomes in the target population, whereas ML-NMR-B applies estimated relative effects to a baseline distribution observed in the target population as is standard practice in NMA and ML-NMR. As an arm-based synthesis ML-UMR cannot estimate effect modifiers and instead estimates treatment-specific prognostic factors, conflating prognostic and effect modifying effects.

Our two-stage construction of the random baseline bridge is a further difference to previous work. In Béliveau's single-stage model, baseline exchangeability is imposed across all studies at once, so baseline information is shared globally and the randomisation within the originally connected sub-networks is not preserved, which can introduce bias. Our approach estimates the baseline random effects distribution separately in the first stage and applies it to only the disconnected study baselines in the second stage. This keeps the randomised comparisons intact and unbiased, lets the exchangeability assumption be applied selectively only to studies where it is judged to hold, whilst still capturing additional uncertainty due to residual between-study variability.

The random baseline bridge requires a treatment to be selected for the baseline synthesis. With fixed relative effects, as in our case study, this choice does not affect $\tau_\mu$, the shape of the predictive distribution, or the subsequent bridged analysis, so any treatment can be chosen. By default, \texttt{multinma} will choose the best-connected treatment as reference for computational efficiency; other choices may be made e.g. for ease of interpretation. Fixed relative effects are typically the default in a population adjustment analysis, since the conditional constancy of relative effects assumption implies that relative effects are constant after adjustment across studies. ML-NMR models with random relative effects are suggested for assessing the validity of the conditional constancy of relative effects assumption \citep{phillippo2023validating}. With random relative effects, heterogeneity in the relative effects feeds into the spread of the baselines, so results can be sensitive to the treatment chosen. A treatment with sufficient data (multiple studies, non-zero events) is then preferable, since the predictive distribution is transported to the disconnected studies and its uncertainty propagated into every bridged comparison. It is also desirable to choose a treatment on which outcomes are known clinically to vary little across populations. If outcomes on that treatment depend only weakly on patient characteristics, unobserved prognostic factors have less scope to make the adjusted baselines differ between studies, so the conditional constancy of absolute effects assumption is more justifiable. Placebo is typically the best-studied common comparator, but a data-rich active treatment may be preferable where placebo is sparsely studied or varies in administration or setting. How much this choice matters under random relative effects will be explored in a simulation study. Whichever treatment is chosen, the baselines pooled in the baseline synthesis need to be exchangeable. If they drift systematically, for example the reported ``placebo creep'' in which placebo response rates rise over calendar time \citep{kerschbaumer2026global}, then pooling them into a single distribution mixes non-exchangeable quantities and can bias the bridged comparisons. With fixed relative effects, such a drift shifts the baselines on every treatment equally, so it cannot be avoided by choosing a different treatment. A simple diagnostic is to plot the study baselines against study year or other study-level features. A clear trend suggests the conditional constancy of absolute effects assumption is unlikely to hold for the bridge.

As for standard ML-NMR in a connected network, estimating effect modifier interactions requires sufficient data, and where this is not available simplifying or identifying assumptions may be required. When the evidence on one or more treatments consists only of single-arm studies (i.e.\ no randomised comparisons), effect modifier interactions cannot be identified for these disconnected treatments. In this case, identifying assumptions are needed, such as assuming interactions are equal to those for another treatment in the same class (the shared effect modifier assumption \citep{phillippo2020multilevel}), or assuming that interactions are zero (no effect modification), or can be informed by informative prior distributions. Work is in progress to extend ML-NMR to leverage additional information on effect modification that is not currently used, such as reported subgroup analyses or published regression coefficients. 

The bridging framework that we propose gives analysts practical tools for judging the plausibility of the conditional constancy of absolute effects assumption, rather than being an untestable assumption. In a random baseline bridge, the between-study baseline standard deviation $\tau_\mu$ from the baseline synthesis quantifies the residual variation in absolute outcomes that remains after adjusting for observed prognostic factors and effect modifiers. If $\tau_\mu$ is well estimated and large, this indicates substantial unobserved factors that differ between studies, potentially violating the assumption. If $\tau_\mu$ is small, there is little unexplained variation in absolute outcomes between studies, and the assumption is more justifiable. Alongside this, overlap ESS\% describes how similar the bridged populations are on observed covariates. Cross-validated predictive performance in the studies providing IPD, as recommended in NICE DSU TSD18 \citep{phillippo2016nice}, checks that absolute outcomes can be sufficiently well predicted with the outcome model given the observed covariates. However, all of these are assessed within the connected network, and none can guarantee accurate prediction into the disconnected study populations or rule out unobserved factors that differ across the bridge itself.

The predictive performance in the case study needs careful interpretation. Individual binary and ordered outcomes carry substantial irreducible randomness, so even a well-specified model will predict individual outcomes imperfectly. Measures such as the Brier score also depend on how common the outcome is, which can make an unadjusted model appear to perform almost as well as an adjusted one. There is substantial literature on validating the performance of prediction and prognostic models, which we suggest are highly relevant and should guide the assessment of predictive performance for unanchored indirect comparisons including ML-NMR-B \citep{steyerberg2010assessing}. For example, the stratified c-statistic for the adjusted model was around 0.6 across thresholds (Table~\ref{tab:cv_metrics}), only modestly better than the 0.5 of the unadjusted model which gives everyone in a study arm the same prediction. No single measure of predictive performance gives a full picture, and how best to assess predictive performance validating the conditional constancy of absolute effects assumption required for bridging is an area for further research. Good predictive performance within the IPD studies (i.e.\ within sample) is also not sufficient for a bridge to succeed, since bridging depends on predicting outcomes out-of-sample in another study across the bridge.

In conclusion, ML-NMR-B extends the ML-NMR framework to accommodate disconnected networks and single-arm studies, enabling estimation of treatment effects for networks of any size in any target population. This addresses a growing need in HTA, where unanchored comparisons and single-arm evidence are increasingly common but existing population adjustment methods handle only a single pair of studies and offer no formal way to judge whether the comparison is robust. Our framework scales to larger disconnected networks, including those with more than two sub-networks, and provides practical tools for judging the plausibility of the conditional constancy of absolute effects assumption on which any such comparison rests. ML-NMR-B is implemented in the \texttt{multinma} R package, giving applied researchers accessible tools for population-adjusted evidence synthesis in disconnected networks.

\section*{Author contributions}
Conceptualization: S.J.P., H.P., D.M.P., N.J.W.; Methodology: S.J.P., D.M.P., N.J.W., H.P.; Software: S.J.P., D.M.P.; Formal analysis: S.J.P.; Visualization: S.J.P.; Supervision: D.M.P., N.J.W., H.P.; Writing - Original Draft: S.J.P.; Writing - Review and Editing: S.J.P., D.M.P., N.J.W., H.P.

\section*{Funding statement}
Financial support for this study was provided by a studentship awarded to Samuel J. Perren by the Engineering and Physical Sciences Research Council (EPSRC) grant number EP/S023569/1. David M. Phillippo was supported by the UK Medical Research Council, grant number MR/W016648/1.

\section*{Competing interests}
The authors declare none.

\section*{Data availability statement}
The synthetic individual patient data and aggregate data for the plaque psoriasis network are available in the \texttt{multinma} R package. Aggregate data for the external studies (Chiricozzi 2019 and PROSPECT) were taken from published reports. Code to reproduce all analyses is available at \url{https://github.com/sjperren/ML-NMR-B}.

\section*{Ethics statement}
This study used only synthetic individual patient data and published aggregate data, so ethical approval was not required.

\bibliographystyle{unsrt}
\bibliography{sample}

\newpage

\section{Appendix}
\setcounter{table}{0}
\renewcommand{\thetable}{A\arabic{table}}
\setcounter{figure}{0}\renewcommand{\thefigure}{A\arabic{figure}}

\begin{table}[!h]
\centering
\caption{Baseline covariate summaries for each study. Reported sample size for UNCOVER-2 and 3 after removing two individuals from each study with missing weight, and one individual from IXORA-S with missing body surface area. Statistics are mean (SD) unless otherwise specified. *Covariate considered a potential effect modifier, included in population adjustment.}
\label{table:Full network studies}
\resizebox{\textwidth}{!}{%
\begin{tabular}{lccccccccc}
\hline
 & CLEAR & ERASURE & FEATURE & FIXTURE & IXORA-S & JUNCTURE & UNCOVER-1 & UNCOVER-2 & UNCOVER-3 \\
 & (N = 676) & (N = 738) & (N = 177) & (N = 1306) & (N = 259) & (N = 182) & (N = 1296) & (N = 1219) & (N = 1339) \\
\hline
Age, years & 44.9 (13.8) & 45.1 (13.1) & 45.9 (13.9) & 44.5 (12.9) & 43.7 (12.8) & 44.7 (13.8) & 45.7 (12.9) & 45.0 (13.0) & 45.7 (13.1) \\
*Body surface area, per cent & 32.3 (17.3) & 31.9 (18.1) & 32.0 (17.3) & 34.4 (18.9) & 29.1 (17.0) & 27.4 (14.7) & 27.7 (17.3) & 26.0 (16.5) & 28.3 (17.1) \\
*Duration of psoriasis, years & 17.8 (12.1) & 17.4 (11.8) & 19.5 (13.0) & 16.5 (12.0) & 18.0 (11.8) & 20.5 (13.4) & 19.6 (11.9) & 18.7 (12.5) & 18.2 (12.2) \\
Baseline PASI score & 21.6 (8.3) & 22.1 (9.4) & 20.8 (8.2) & 23.7 (10.2) & 21.3 (8.5) & 20.1 (7.3) & 20.1 (8.0) & 19.6 (7.2) & 20.9 (8.2) \\
*Previous systemic treatment (\%) & 67.5 & 63.0 & 67.2 & 64.0 & 92.3 & 55.5 & 71.3 & 64.2 & 57.1 \\
*Psoriatic arthritis (\%) & 18.2 & 23.2 & 16.4 & 14.7 & 14.7 & 23.1 & 26.3 & 23.6 & 20.5 \\
Male (\%) & 71.2 & 69.0 & 66.1 & 71.1 & 67.2 & 68.7 & 68.1 & 67.0 & 68.2 \\
*Weight, kg & 87.3 (21.0) & 88.5 (23.8) & 91.6 (24.4) & 83.3 (20.8) & 87.7 (22.3) & 91.6 (25.3) & 92.2 (23.8) & 91.6 (22.2) & 91.2 (23.5) \\
\hline
\end{tabular}}
\end{table}

\begin{table}[!h]
\centering
\caption{Covariate summaries for each external target population. Statistics are mean (SD) unless otherwise specified. *Covariate considered a potential effect modifier, included in population adjustment.}
\label{table:external studies}
\begin{tabular}{lcc}
\hline
 & Chiricozzi 2019 & PROSPECT \\
 & (N = 330) & (N = 1509) \\
\hline
Age, years & 51.9 (14.6) & 48.1 (13.7) \\
Baseline PASI score & 16.6 (8.2) & 17.7 (12.5) \\
*Body surface area, per cent & 23.0 (16.8) & 18.7 (18.4) \\
*Duration of psoriasis, years & 16.9 (10.8) & 19.6 (13.5) \\
Male (\%) & 68.2 & 62.4 \\
*Previous systemic treatment (\%) & 90.6 & 91.0 \\
*Psoriatic arthritis (\%) & 21.5 & 20.2 \\
*Weight, kg & 78.3 (15.9) & 87.5 (20.3) \\
\hline
\end{tabular}
\end{table}

\footnotesize

\begin{longtable}{lccc}
\caption{Estimated population-average probabilities of achieving PASI75 (posterior mean and 95\% credible interval) in the FEATURE, FIXTURE and PROSPECT populations, by treatment and bridging method, from the covariate-adjusted (ML-NMR) and unadjusted (NMA) models.} \label{tab:population_model_adjusted} \\
\hline
Treatment/Model & FEATURE & FIXTURE & PROSPECT \\
\hline
\endfirsthead
\hline
Treatment/Model & FEATURE & FIXTURE & PROSPECT \\
\hline
\endhead

\textbf{PBO} & & & \\
\rowcolor{gray!10} \quad Random (3P) ML-NMR & 0.06 (0.04 - 0.09) & 0.04 (0.03 - 0.06) & 0.03 (0.02 - 0.05) \\
\rowcolor{gray!10} \quad Random (3P) NMA & 0.06 (0.04 - 0.09) & 0.05 (0.03 - 0.07) & 0.04 (0.02 - 0.06) \\
\quad Random (1P) ML-NMR & 0.07 (0.03 - 0.14) & 0.04 (0.03 - 0.06) & 0.04 (0.02 - 0.07) \\
\quad Random (1P) NMA & 0.07 (0.02 - 0.16) & 0.05 (0.03 - 0.07) & 0.04 (0.01 - 0.10) \\
\rowcolor{gray!10} \quad Fixed (UNC-3/ERA) ML-NMR & 0.09 (0.05 - 0.13) & 0.04 (0.03 - 0.06) & 0.05 (0.03 - 0.07) \\
\rowcolor{gray!10} \quad Fixed (UNC-3/ERA) NMA & 0.07 (0.04 - 0.11) & 0.05 (0.03 - 0.07) & 0.05 (0.03 - 0.07) \\
\quad Fixed (JUNC/IXOR) ML-NMR & 0.07 (0.03 - 0.12) & 0.04 (0.03 - 0.06) & 0.03 (0.01 - 0.07) \\
\quad Fixed (JUNC/IXOR) NMA & 0.07 (0.03 - 0.12) & 0.05 (0.03 - 0.07) & 0.04 (0.02 - 0.07) \\
\rowcolor{gray!10} \quad External (PROSPECT) ML-NMR & 0.09 (0.05 - 0.16) & 0.04 (0.03 - 0.06) & 0.05 (0.03 - 0.09) \\
\rowcolor{gray!10} \quad External (PROSPECT) NMA & 0.09 (0.05 - 0.16) & 0.05 (0.03 - 0.07) & 0.06 (0.03 - 0.10) \\
\quad External (Chiricozzi) ML-NMR & 0.14 (0.08 - 0.22) & 0.04 (0.03 - 0.06) & 0.08 (0.04 - 0.13) \\
\quad External (Chiricozzi) NMA & 0.13 (0.06 - 0.21) & 0.05 (0.03 - 0.07) & 0.08 (0.05 - 0.13) \\
\rowcolor{gray!10} \quad Full ML-NMR & 0.05 (0.03 - 0.08) & 0.04 (0.03 - 0.05) & 0.03 (0.02 - 0.05) \\
\rowcolor{gray!10} \quad Full NMA & 0.05 (0.03 - 0.07) & 0.04 (0.03 - 0.06) & 0.03 (0.02 - 0.05) \\
\hline
\textbf{ETN} & & & \\
\rowcolor{gray!10} \quad Random (3P) ML-NMR & 0.46 (0.37 - 0.55) & 0.45 (0.41 - 0.50) & 0.39 (0.29 - 0.48) \\
\rowcolor{gray!10} \quad Random (3P) NMA & 0.48 (0.39 - 0.58) & 0.44 (0.40 - 0.48) & 0.39 (0.30 - 0.49) \\
\quad Random (1P) ML-NMR & 0.49 (0.34 - 0.65) & 0.45 (0.40 - 0.50) & 0.40 (0.27 - 0.56) \\
\quad Random (1P) NMA & 0.50 (0.31 - 0.70) & 0.44 (0.39 - 0.49) & 0.41 (0.25 - 0.61) \\
\rowcolor{gray!10} \quad Fixed (UNC-3/ERA) ML-NMR & 0.53 (0.44 - 0.62) & 0.45 (0.41 - 0.50) & 0.45 (0.37 - 0.52) \\
\rowcolor{gray!10} \quad Fixed (UNC-3/ERA) NMA & 0.52 (0.43 - 0.61) & 0.44 (0.39 - 0.48) & 0.43 (0.36 - 0.49) \\
\quad Fixed (JUNC/IXOR) ML-NMR & 0.47 (0.34 - 0.61) & 0.45 (0.41 - 0.50) & 0.39 (0.27 - 0.51) \\
\quad Fixed (JUNC/IXOR) NMA & 0.49 (0.35 - 0.62) & 0.44 (0.39 - 0.49) & 0.40 (0.29 - 0.52) \\
\rowcolor{gray!10} \quad External (PROSPECT) ML-NMR & 0.55 (0.43 - 0.67) & 0.45 (0.40 - 0.50) & 0.47 (0.37 - 0.56) \\
\rowcolor{gray!10} \quad External (PROSPECT) NMA & 0.57 (0.45 - 0.69) & 0.44 (0.39 - 0.49) & 0.48 (0.38 - 0.57) \\
\quad External (Chiricozzi) ML-NMR & 0.64 (0.51 - 0.75) & 0.45 (0.41 - 0.50) & 0.56 (0.45 - 0.66) \\
\quad External (Chiricozzi) NMA & 0.63 (0.51 - 0.75) & 0.44 (0.40 - 0.49) & 0.54 (0.44 - 0.64) \\
\rowcolor{gray!10} \quad Full ML-NMR & 0.45 (0.37 - 0.54) & 0.44 (0.40 - 0.49) & 0.40 (0.34 - 0.47) \\
\rowcolor{gray!10} \quad Full NMA & 0.45 (0.36 - 0.53) & 0.43 (0.39 - 0.47) & 0.39 (0.34 - 0.45) \\
\hline
\textbf{IXE Q2W} & & & \\
\rowcolor{gray!10} \quad Random (3P) ML-NMR & 0.88 (0.84 - 0.92) & 0.88 (0.85 - 0.91) & 0.84 (0.78 - 0.89) \\
\rowcolor{gray!10} \quad Random (3P) NMA & 0.90 (0.85 - 0.94) & 0.88 (0.85 - 0.91) & 0.85 (0.79 - 0.90) \\
\quad Random (1P) ML-NMR & 0.89 (0.81 - 0.96) & 0.88 (0.84 - 0.91) & 0.85 (0.75 - 0.92) \\
\quad Random (1P) NMA & 0.90 (0.80 - 0.97) & 0.88 (0.85 - 0.91) & 0.86 (0.74 - 0.94) \\
\rowcolor{gray!10} \quad Fixed (UNC-3/ERA) ML-NMR & 0.91 (0.87 - 0.95) & 0.88 (0.84 - 0.91) & 0.87 (0.84 - 0.91) \\
\rowcolor{gray!10} \quad Fixed (UNC-3/ERA) NMA & 0.91 (0.87 - 0.95) & 0.88 (0.85 - 0.91) & 0.87 (0.84 - 0.90) \\
\quad Fixed (JUNC/IXOR) ML-NMR & 0.89 (0.81 - 0.94) & 0.88 (0.85 - 0.91) & 0.84 (0.76 - 0.90) \\
\quad Fixed (JUNC/IXOR) NMA & 0.90 (0.83 - 0.95) & 0.88 (0.85 - 0.91) & 0.86 (0.78 - 0.91) \\
\rowcolor{gray!10} \quad External (PROSPECT) ML-NMR & 0.92 (0.87 - 0.96) & 0.88 (0.84 - 0.91) & 0.88 (0.84 - 0.92) \\
\rowcolor{gray!10} \quad External (PROSPECT) NMA & 0.93 (0.89 - 0.96) & 0.88 (0.85 - 0.91) & 0.90 (0.86 - 0.93) \\
\quad External (Chiricozzi) ML-NMR & 0.95 (0.91 - 0.98) & 0.88 (0.85 - 0.91) & 0.92 (0.88 - 0.95) \\
\quad External (Chiricozzi) NMA & 0.95 (0.91 - 0.98) & 0.88 (0.85 - 0.91) & 0.92 (0.88 - 0.95) \\
\rowcolor{gray!10} \quad Full ML-NMR & 0.88 (0.83 - 0.92) & 0.87 (0.84 - 0.90) & 0.85 (0.81 - 0.88) \\
\rowcolor{gray!10} \quad Full NMA & 0.88 (0.83 - 0.92) & 0.87 (0.84 - 0.90) & 0.85 (0.81 - 0.89) \\
\hline
\textbf{IXE Q4W} & & & \\
\rowcolor{gray!10} \quad Random (3P) ML-NMR & 0.84 (0.78 - 0.89) & 0.83 (0.79 - 0.87) & 0.78 (0.71 - 0.85) \\
\rowcolor{gray!10} \quad Random (3P) NMA & 0.85 (0.79 - 0.90) & 0.83 (0.78 - 0.86) & 0.79 (0.71 - 0.86) \\
\quad Random (1P) ML-NMR & 0.85 (0.76 - 0.93) & 0.83 (0.79 - 0.87) & 0.79 (0.68 - 0.89) \\
\quad Random (1P) NMA & 0.85 (0.73 - 0.95) & 0.83 (0.79 - 0.86) & 0.80 (0.65 - 0.91) \\
\rowcolor{gray!10} \quad Fixed (UNC-3/ERA) ML-NMR & 0.88 (0.83 - 0.92) & 0.83 (0.79 - 0.87) & 0.83 (0.78 - 0.87) \\
\rowcolor{gray!10} \quad Fixed (UNC-3/ERA) NMA & 0.87 (0.82 - 0.91) & 0.83 (0.79 - 0.86) & 0.82 (0.77 - 0.86) \\
\quad Fixed (JUNC/IXOR) ML-NMR & 0.84 (0.75 - 0.91) & 0.83 (0.79 - 0.87) & 0.78 (0.69 - 0.86) \\
\quad Fixed (JUNC/IXOR) NMA & 0.85 (0.76 - 0.92) & 0.83 (0.78 - 0.86) & 0.79 (0.70 - 0.87) \\
\rowcolor{gray!10} \quad External (PROSPECT) ML-NMR & 0.88 (0.82 - 0.94) & 0.83 (0.79 - 0.87) & 0.84 (0.77 - 0.89) \\
\rowcolor{gray!10} \quad External (PROSPECT) NMA & 0.89 (0.83 - 0.94) & 0.82 (0.78 - 0.86) & 0.85 (0.79 - 0.90) \\
\quad External (Chiricozzi) ML-NMR & 0.92 (0.87 - 0.96) & 0.83 (0.79 - 0.87) & 0.89 (0.83 - 0.93) \\
\quad External (Chiricozzi) NMA & 0.92 (0.87 - 0.96) & 0.83 (0.79 - 0.86) & 0.88 (0.83 - 0.93) \\
\rowcolor{gray!10} \quad Full ML-NMR & 0.83 (0.77 - 0.89) & 0.82 (0.78 - 0.86) & 0.79 (0.74 - 0.84) \\
\rowcolor{gray!10} \quad Full NMA & 0.83 (0.76 - 0.88) & 0.82 (0.78 - 0.85) & 0.79 (0.74 - 0.83) \\
\hline
\textbf{SEC 150} & & & \\
\rowcolor{gray!10} \quad Random (3P) ML-NMR & 0.68 (0.61 - 0.74) & 0.67 (0.57 - 0.75) & 0.60 (0.53 - 0.66) \\
\rowcolor{gray!10} \quad Random (3P) NMA & 0.69 (0.62 - 0.75) & 0.65 (0.55 - 0.74) & 0.60 (0.53 - 0.67) \\
\quad Random (1P) ML-NMR & 0.69 (0.61 - 0.76) & 0.65 (0.50 - 0.77) & 0.60 (0.53 - 0.66) \\
\quad Random (1P) NMA & 0.69 (0.61 - 0.76) & 0.63 (0.43 - 0.79) & 0.60 (0.54 - 0.67) \\
\rowcolor{gray!10} \quad Fixed (UNC-3/ERA) ML-NMR & 0.69 (0.61 - 0.76) & 0.61 (0.54 - 0.68) & 0.60 (0.53 - 0.67) \\
\rowcolor{gray!10} \quad Fixed (UNC-3/ERA) NMA & 0.69 (0.61 - 0.76) & 0.62 (0.54 - 0.68) & 0.60 (0.54 - 0.67) \\
\quad Fixed (JUNC/IXOR) ML-NMR & 0.69 (0.61 - 0.76) & 0.66 (0.54 - 0.78) & 0.60 (0.53 - 0.66) \\
\quad Fixed (JUNC/IXOR) NMA & 0.69 (0.61 - 0.76) & 0.64 (0.52 - 0.75) & 0.60 (0.54 - 0.67) \\
\rowcolor{gray!10} \quad External (PROSPECT) ML-NMR & 0.69 (0.61 - 0.75) & 0.59 (0.47 - 0.70) & 0.60 (0.53 - 0.66) \\
\rowcolor{gray!10} \quad External (PROSPECT) NMA & 0.69 (0.61 - 0.76) & 0.56 (0.45 - 0.68) & 0.60 (0.53 - 0.67) \\
\quad External (Chiricozzi) ML-NMR & 0.69 (0.61 - 0.76) & 0.50 (0.37 - 0.63) & 0.60 (0.53 - 0.66) \\
\quad External (Chiricozzi) NMA & 0.69 (0.61 - 0.76) & 0.50 (0.38 - 0.63) & 0.60 (0.54 - 0.67) \\
\rowcolor{gray!10} \quad Full ML-NMR & 0.68 (0.61 - 0.75) & 0.67 (0.63 - 0.70) & 0.63 (0.58 - 0.68) \\
\rowcolor{gray!10} \quad Full NMA & 0.68 (0.61 - 0.75) & 0.67 (0.63 - 0.70) & 0.63 (0.58 - 0.68) \\
\hline
\textbf{SEC 300} & & & \\
\rowcolor{gray!10} \quad Random (3P) ML-NMR & 0.83 (0.78 - 0.87) & 0.82 (0.74 - 0.88) & 0.77 (0.74 - 0.79) \\
\rowcolor{gray!10} \quad Random (3P) NMA & 0.83 (0.78 - 0.87) & 0.80 (0.72 - 0.86) & 0.77 (0.74 - 0.79) \\
\quad Random (1P) ML-NMR & 0.83 (0.78 - 0.88) & 0.80 (0.68 - 0.89) & 0.77 (0.74 - 0.79) \\
\quad Random (1P) NMA & 0.83 (0.77 - 0.88) & 0.79 (0.62 - 0.89) & 0.77 (0.74 - 0.79) \\
\rowcolor{gray!10} \quad Fixed (UNC-3/ERA) ML-NMR & 0.83 (0.77 - 0.88) & 0.77 (0.71 - 0.83) & 0.77 (0.74 - 0.79) \\
\rowcolor{gray!10} \quad Fixed (UNC-3/ERA) NMA & 0.83 (0.77 - 0.88) & 0.78 (0.72 - 0.83) & 0.77 (0.74 - 0.79) \\
\quad Fixed (JUNC/IXOR) ML-NMR & 0.83 (0.77 - 0.88) & 0.81 (0.72 - 0.89) & 0.77 (0.74 - 0.79) \\
\quad Fixed (JUNC/IXOR) NMA & 0.83 (0.77 - 0.88) & 0.80 (0.70 - 0.87) & 0.77 (0.75 - 0.79) \\
\rowcolor{gray!10} \quad External (PROSPECT) ML-NMR & 0.83 (0.77 - 0.88) & 0.75 (0.67 - 0.83) & 0.77 (0.74 - 0.79) \\
\rowcolor{gray!10} \quad External (PROSPECT) NMA & 0.83 (0.77 - 0.88) & 0.73 (0.65 - 0.81) & 0.77 (0.74 - 0.79) \\
\quad External (Chiricozzi) ML-NMR & 0.83 (0.77 - 0.88) & 0.68 (0.58 - 0.77) & 0.77 (0.74 - 0.79) \\
\quad External (Chiricozzi) NMA & 0.83 (0.77 - 0.88) & 0.68 (0.58 - 0.77) & 0.77 (0.74 - 0.79) \\
\rowcolor{gray!10} \quad Full ML-NMR & 0.81 (0.75 - 0.86) & 0.80 (0.77 - 0.82) & 0.77 (0.74 - 0.79) \\
\rowcolor{gray!10} \quad Full NMA & 0.81 (0.75 - 0.86) & 0.80 (0.77 - 0.82) & 0.77 (0.74 - 0.79) \\
\hline
\textbf{UST} & & & \\
\rowcolor{gray!10} \quad Random (3P) ML-NMR & 0.67 (0.54 - 0.80) & 0.65 (0.51 - 0.76) & 0.59 (0.45 - 0.73) \\
\rowcolor{gray!10} \quad Random (3P) NMA & 0.70 (0.57 - 0.81) & 0.66 (0.55 - 0.76) & 0.62 (0.48 - 0.75) \\
\quad Random (1P) ML-NMR & 0.69 (0.51 - 0.86) & 0.65 (0.51 - 0.77) & 0.61 (0.43 - 0.78) \\
\quad Random (1P) NMA & 0.71 (0.51 - 0.87) & 0.66 (0.55 - 0.77) & 0.63 (0.42 - 0.80) \\
\rowcolor{gray!10} \quad Fixed (UNC-3/ERA) ML-NMR & 0.73 (0.61 - 0.84) & 0.64 (0.51 - 0.76) & 0.65 (0.52 - 0.77) \\
\rowcolor{gray!10} \quad Fixed (UNC-3/ERA) NMA & 0.73 (0.60 - 0.83) & 0.66 (0.55 - 0.76) & 0.65 (0.53 - 0.75) \\
\quad Fixed (JUNC/IXOR) ML-NMR & 0.68 (0.55 - 0.80) & 0.64 (0.51 - 0.77) & 0.60 (0.48 - 0.71) \\
\quad Fixed (JUNC/IXOR) NMA & 0.70 (0.58 - 0.81) & 0.66 (0.55 - 0.76) & 0.62 (0.51 - 0.72) \\
\rowcolor{gray!10} \quad External (PROSPECT) ML-NMR & 0.75 (0.64 - 0.84) & 0.64 (0.50 - 0.76) & 0.67 (0.58 - 0.75) \\
\rowcolor{gray!10} \quad External (PROSPECT) NMA & 0.77 (0.68 - 0.85) & 0.66 (0.55 - 0.76) & 0.69 (0.62 - 0.76) \\
\quad External (Chiricozzi) ML-NMR & 0.81 (0.71 - 0.90) & 0.65 (0.51 - 0.77) & 0.75 (0.66 - 0.83) \\
\quad External (Chiricozzi) NMA & 0.82 (0.73 - 0.89) & 0.66 (0.55 - 0.77) & 0.75 (0.67 - 0.81) \\
\rowcolor{gray!10} \quad Full ML-NMR & 0.66 (0.57 - 0.75) & 0.64 (0.57 - 0.70) & 0.61 (0.52 - 0.70) \\
\rowcolor{gray!10} \quad Full NMA & 0.66 (0.57 - 0.74) & 0.65 (0.59 - 0.71) & 0.61 (0.55 - 0.67) \\
\hline
\end{longtable}

\begin{longtable}{lccc}
\caption{Estimated population-average relative treatment effects versus placebo on the probit scale (posterior mean and 95\% credible interval) in the FEATURE, FIXTURE and PROSPECT populations, by treatment and bridging method, from the covariate-adjusted (ML-NMR) and unadjusted (NMA) models.} \label{tab:probit_results} \\
\hline
Treatment/Model & FEATURE & FIXTURE & PROSPECT \\
\hline
\endfirsthead
\hline
Treatment/Model & FEATURE & FIXTURE & PROSPECT \\
\hline
\endhead

\textbf{ETN} & & & \\
\rowcolor{gray!10} \quad Random (3P) ML-NMR & 1.46 (1.32 - 1.60) & 1.61 (1.46 - 1.77) & 1.53 (1.33 - 1.75) \\
\rowcolor{gray!10} \quad Random (3P) NMA & 1.51 (1.37 - 1.65) & 1.51 (1.37 - 1.65) & 1.51 (1.37 - 1.65) \\
\quad Random (1P) ML-NMR & 1.46 (1.31 - 1.61) & 1.62 (1.45 - 1.79) & 1.53 (1.31 - 1.76) \\
\quad Random (1P) NMA & 1.51 (1.37 - 1.66) & 1.51 (1.37 - 1.66) & 1.51 (1.37 - 1.66) \\
\rowcolor{gray!10} \quad Fixed (UNC-3/ERA) ML-NMR & 1.45 (1.31 - 1.60) & 1.61 (1.46 - 1.77) & 1.53 (1.31 - 1.75) \\
\rowcolor{gray!10} \quad Fixed (UNC-3/ERA) NMA & 1.51 (1.37 - 1.65) & 1.51 (1.37 - 1.65) & 1.51 (1.37 - 1.65) \\
\quad Fixed (JUNC/IXOR) ML-NMR & 1.46 (1.31 - 1.61) & 1.62 (1.46 - 1.78) & 1.53 (1.32 - 1.75) \\
\quad Fixed (JUNC/IXOR) NMA & 1.51 (1.37 - 1.65) & 1.51 (1.37 - 1.65) & 1.51 (1.37 - 1.65) \\
\rowcolor{gray!10} \quad External (PROSPECT) ML-NMR & 1.45 (1.31 - 1.60) & 1.61 (1.46 - 1.77) & 1.53 (1.32 - 1.75) \\
\rowcolor{gray!10} \quad External (PROSPECT) NMA & 1.51 (1.37 - 1.65) & 1.51 (1.37 - 1.65) & 1.51 (1.37 - 1.65) \\
\quad External (Chiricozzi) ML-NMR & 1.45 (1.30 - 1.60) & 1.62 (1.46 - 1.78) & 1.54 (1.33 - 1.75) \\
\quad External (Chiricozzi) NMA & 1.51 (1.38 - 1.65) & 1.51 (1.38 - 1.65) & 1.51 (1.38 - 1.65) \\
\rowcolor{gray!10} \quad Full ML-NMR & 1.52 (1.39 - 1.66) & 1.66 (1.50 - 1.80) & 1.57 (1.36 - 1.79) \\
\rowcolor{gray!10} \quad Full NMA & 1.54 (1.41 - 1.68) & 1.54 (1.41 - 1.68) & 1.54 (1.41 - 1.68) \\
\hline
\textbf{IXE Q2W} & & & \\
\rowcolor{gray!10} \quad Random (3P) ML-NMR & 2.77 (2.62 - 2.92) & 2.91 (2.75 - 3.07) & 2.86 (2.66 - 3.07) \\
\rowcolor{gray!10} \quad Random (3P) NMA & 2.84 (2.70 - 2.97) & 2.84 (2.70 - 2.97) & 2.84 (2.70 - 2.97) \\
\quad Random (1P) ML-NMR & 2.77 (2.62 - 2.92) & 2.91 (2.75 - 3.08) & 2.87 (2.65 - 3.08) \\
\quad Random (1P) NMA & 2.84 (2.70 - 2.99) & 2.84 (2.70 - 2.99) & 2.84 (2.70 - 2.99) \\
\rowcolor{gray!10} \quad Fixed (UNC-3/ERA) ML-NMR & 2.77 (2.62 - 2.91) & 2.91 (2.75 - 3.07) & 2.86 (2.66 - 3.07) \\
\rowcolor{gray!10} \quad Fixed (UNC-3/ERA) NMA & 2.84 (2.70 - 2.99) & 2.84 (2.70 - 2.99) & 2.84 (2.70 - 2.99) \\
\quad Fixed (JUNC/IXOR) ML-NMR & 2.77 (2.62 - 2.92) & 2.91 (2.75 - 3.08) & 2.86 (2.67 - 3.07) \\
\quad Fixed (JUNC/IXOR) NMA & 2.84 (2.70 - 2.98) & 2.84 (2.70 - 2.98) & 2.84 (2.70 - 2.98) \\
\rowcolor{gray!10} \quad External (PROSPECT) ML-NMR & 2.76 (2.62 - 2.91) & 2.91 (2.75 - 3.07) & 2.86 (2.66 - 3.06) \\
\rowcolor{gray!10} \quad External (PROSPECT) NMA & 2.84 (2.70 - 2.98) & 2.84 (2.70 - 2.98) & 2.84 (2.70 - 2.98) \\
\quad External (Chiricozzi) ML-NMR & 2.77 (2.62 - 2.92) & 2.91 (2.75 - 3.08) & 2.87 (2.67 - 3.08) \\
\quad External (Chiricozzi) NMA & 2.84 (2.70 - 2.99) & 2.84 (2.70 - 2.99) & 2.84 (2.70 - 2.99) \\
\rowcolor{gray!10} \quad Full ML-NMR & 2.82 (2.68 - 2.96) & 2.93 (2.78 - 3.10) & 2.89 (2.69 - 3.10) \\
\rowcolor{gray!10} \quad Full NMA & 2.86 (2.73 - 3.00) & 2.86 (2.73 - 3.00) & 2.86 (2.73 - 3.00) \\
\hline
\textbf{IXE Q4W} & & & \\
\rowcolor{gray!10} \quad Random (3P) ML-NMR & 2.55 (2.41 - 2.71) & 2.69 (2.54 - 2.85) & 2.65 (2.45 - 2.86) \\
\rowcolor{gray!10} \quad Random (3P) NMA & 2.60 (2.46 - 2.74) & 2.60 (2.46 - 2.74) & 2.60 (2.46 - 2.74) \\
\quad Random (1P) ML-NMR & 2.56 (2.41 - 2.71) & 2.70 (2.53 - 2.87) & 2.65 (2.44 - 2.87) \\
\quad Random (1P) NMA & 2.60 (2.46 - 2.75) & 2.60 (2.46 - 2.75) & 2.60 (2.46 - 2.75) \\
\rowcolor{gray!10} \quad Fixed (UNC-3/ERA) ML-NMR & 2.55 (2.41 - 2.70) & 2.70 (2.54 - 2.86) & 2.65 (2.44 - 2.85) \\
\rowcolor{gray!10} \quad Fixed (UNC-3/ERA) NMA & 2.60 (2.46 - 2.74) & 2.60 (2.46 - 2.74) & 2.60 (2.46 - 2.74) \\
\quad Fixed (JUNC/IXOR) ML-NMR & 2.56 (2.41 - 2.71) & 2.70 (2.54 - 2.87) & 2.65 (2.45 - 2.85) \\
\quad Fixed (JUNC/IXOR) NMA & 2.60 (2.46 - 2.74) & 2.60 (2.46 - 2.74) & 2.60 (2.46 - 2.74) \\
\rowcolor{gray!10} \quad External (PROSPECT) ML-NMR & 2.55 (2.40 - 2.70) & 2.69 (2.53 - 2.85) & 2.64 (2.45 - 2.85) \\
\rowcolor{gray!10} \quad External (PROSPECT) NMA & 2.60 (2.45 - 2.74) & 2.60 (2.45 - 2.74) & 2.60 (2.45 - 2.74) \\
\quad External (Chiricozzi) ML-NMR & 2.56 (2.41 - 2.70) & 2.70 (2.54 - 2.86) & 2.65 (2.46 - 2.87) \\
\quad External (Chiricozzi) NMA & 2.60 (2.46 - 2.74) & 2.60 (2.46 - 2.74) & 2.60 (2.46 - 2.74) \\
\rowcolor{gray!10} \quad Full ML-NMR & 2.60 (2.46 - 2.75) & 2.72 (2.57 - 2.88) & 2.68 (2.48 - 2.89) \\
\rowcolor{gray!10} \quad Full NMA & 2.62 (2.49 - 2.76) & 2.62 (2.49 - 2.76) & 2.62 (2.49 - 2.76) \\
\hline
\textbf{SEC 150} & & & \\
\rowcolor{gray!10} \quad Random (3P) ML-NMR & 2.03 (1.83 - 2.23) & 2.17 (1.97 - 2.36) & 2.12 (1.89 - 2.34) \\
\rowcolor{gray!10} \quad Random (3P) NMA & 2.04 (1.85 - 2.24) & 2.04 (1.85 - 2.24) & 2.04 (1.85 - 2.24) \\
\quad Random (1P) ML-NMR & 1.98 (1.63 - 2.30) & 2.12 (1.76 - 2.43) & 2.07 (1.70 - 2.41) \\
\quad Random (1P) NMA & 2.01 (1.53 - 2.45) & 2.01 (1.53 - 2.45) & 2.01 (1.53 - 2.45) \\
\rowcolor{gray!10} \quad Fixed (UNC-3/ERA) ML-NMR & 1.87 (1.69 - 2.06) & 2.01 (1.81 - 2.21) & 1.96 (1.72 - 2.21) \\
\rowcolor{gray!10} \quad Fixed (UNC-3/ERA) NMA & 1.96 (1.77 - 2.14) & 1.96 (1.77 - 2.14) & 1.96 (1.77 - 2.14) \\
\quad Fixed (JUNC/IXOR) ML-NMR & 2.02 (1.70 - 2.35) & 2.16 (1.84 - 2.49) & 2.11 (1.76 - 2.47) \\
\quad Fixed (JUNC/IXOR) NMA & 2.03 (1.71 - 2.35) & 2.03 (1.71 - 2.35) & 2.03 (1.71 - 2.35) \\
\rowcolor{gray!10} \quad External (PROSPECT) ML-NMR & 1.82 (1.53 - 2.12) & 1.96 (1.66 - 2.26) & 1.91 (1.59 - 2.24) \\
\rowcolor{gray!10} \quad External (PROSPECT) NMA & 1.83 (1.54 - 2.13) & 1.83 (1.54 - 2.13) & 1.83 (1.54 - 2.13) \\
\quad External (Chiricozzi) ML-NMR & 1.60 (1.29 - 1.90) & 1.73 (1.41 - 2.05) & 1.69 (1.35 - 2.02) \\
\quad External (Chiricozzi) NMA & 1.67 (1.37 - 1.98) & 1.67 (1.37 - 1.98) & 1.67 (1.37 - 1.98) \\
\rowcolor{gray!10} \quad Full ML-NMR & 2.11 (1.96 - 2.28) & 2.23 (2.07 - 2.40) & 2.19 (1.96 - 2.42) \\
\rowcolor{gray!10} \quad Full NMA & 2.14 (2.00 - 2.30) & 2.14 (2.00 - 2.30) & 2.14 (2.00 - 2.30) \\
\hline
\textbf{SEC 300} & & & \\
\rowcolor{gray!10} \quad Random (3P) ML-NMR & 2.50 (2.30 - 2.69) & 2.64 (2.44 - 2.84) & 2.59 (2.37 - 2.82) \\
\rowcolor{gray!10} \quad Random (3P) NMA & 2.51 (2.31 - 2.71) & 2.51 (2.31 - 2.71) & 2.51 (2.31 - 2.71) \\
\quad Random (1P) ML-NMR & 2.45 (2.10 - 2.77) & 2.59 (2.23 - 2.92) & 2.55 (2.17 - 2.89) \\
\quad Random (1P) NMA & 2.47 (2.00 - 2.90) & 2.47 (2.00 - 2.90) & 2.47 (2.00 - 2.90) \\
\rowcolor{gray!10} \quad Fixed (UNC-3/ERA) ML-NMR & 2.34 (2.16 - 2.53) & 2.48 (2.29 - 2.68) & 2.43 (2.20 - 2.67) \\
\rowcolor{gray!10} \quad Fixed (UNC-3/ERA) NMA & 2.42 (2.24 - 2.60) & 2.42 (2.24 - 2.60) & 2.42 (2.24 - 2.60) \\
\quad Fixed (JUNC/IXOR) ML-NMR & 2.49 (2.18 - 2.80) & 2.63 (2.32 - 2.94) & 2.59 (2.24 - 2.93) \\
\quad Fixed (JUNC/IXOR) NMA & 2.50 (2.17 - 2.82) & 2.50 (2.17 - 2.82) & 2.50 (2.17 - 2.82) \\
\rowcolor{gray!10} \quad External (PROSPECT) ML-NMR & 2.29 (2.04 - 2.55) & 2.43 (2.17 - 2.70) & 2.38 (2.09 - 2.67) \\
\rowcolor{gray!10} \quad External (PROSPECT) NMA & 2.29 (2.05 - 2.54) & 2.29 (2.05 - 2.54) & 2.29 (2.05 - 2.54) \\
\quad External (Chiricozzi) ML-NMR & 2.06 (1.79 - 2.34) & 2.20 (1.92 - 2.48) & 2.16 (1.85 - 2.46) \\
\quad External (Chiricozzi) NMA & 2.13 (1.87 - 2.41) & 2.13 (1.87 - 2.41) & 2.13 (1.87 - 2.41) \\
\rowcolor{gray!10} \quad Full ML-NMR & 2.51 (2.36 - 2.67) & 2.63 (2.47 - 2.79) & 2.59 (2.37 - 2.83) \\
\rowcolor{gray!10} \quad Full NMA & 2.54 (2.40 - 2.69) & 2.54 (2.40 - 2.69) & 2.54 (2.40 - 2.69) \\
\hline
\textbf{UST} & & & \\
\rowcolor{gray!10} \quad Random (3P) ML-NMR & 2.02 (1.69 - 2.35) & 2.11 (1.76 - 2.46) & 2.07 (1.72 - 2.45) \\
\rowcolor{gray!10} \quad Random (3P) NMA & 2.08 (1.79 - 2.38) & 2.08 (1.79 - 2.38) & 2.08 (1.79 - 2.38) \\
\quad Random (1P) ML-NMR & 2.02 (1.68 - 2.37) & 2.12 (1.77 - 2.48) & 2.08 (1.69 - 2.47) \\
\quad Random (1P) NMA & 2.08 (1.78 - 2.39) & 2.08 (1.78 - 2.39) & 2.08 (1.78 - 2.39) \\
\rowcolor{gray!10} \quad Fixed (UNC-3/ERA) ML-NMR & 2.01 (1.68 - 2.34) & 2.11 (1.76 - 2.45) & 2.07 (1.69 - 2.45) \\
\rowcolor{gray!10} \quad Fixed (UNC-3/ERA) NMA & 2.08 (1.79 - 2.37) & 2.08 (1.79 - 2.37) & 2.08 (1.79 - 2.37) \\
\quad Fixed (JUNC/IXOR) ML-NMR & 2.01 (1.66 - 2.35) & 2.11 (1.76 - 2.45) & 2.07 (1.68 - 2.45) \\
\quad Fixed (JUNC/IXOR) NMA & 2.08 (1.78 - 2.37) & 2.08 (1.78 - 2.37) & 2.08 (1.78 - 2.37) \\
\rowcolor{gray!10} \quad External (PROSPECT) ML-NMR & 2.00 (1.66 - 2.35) & 2.11 (1.76 - 2.45) & 2.07 (1.69 - 2.44) \\
\rowcolor{gray!10} \quad External (PROSPECT) NMA & 2.08 (1.77 - 2.38) & 2.08 (1.77 - 2.38) & 2.08 (1.77 - 2.38) \\
\quad External (Chiricozzi) ML-NMR & 2.01 (1.66 - 2.35) & 2.12 (1.77 - 2.47) & 2.08 (1.70 - 2.46) \\
\quad External (Chiricozzi) NMA & 2.08 (1.79 - 2.38) & 2.08 (1.79 - 2.38) & 2.08 (1.79 - 2.38) \\
\rowcolor{gray!10} \quad Full ML-NMR & 2.07 (1.86 - 2.27) & 2.15 (1.93 - 2.37) & 2.12 (1.80 - 2.42) \\
\rowcolor{gray!10} \quad Full NMA & 2.10 (1.91 - 2.29) & 2.10 (1.91 - 2.29) & 2.10 (1.91 - 2.29) \\
\hline
\end{longtable}

\normalsize

\begin{figure}[htbp] 
    \centering
    \includegraphics[width=\textwidth]{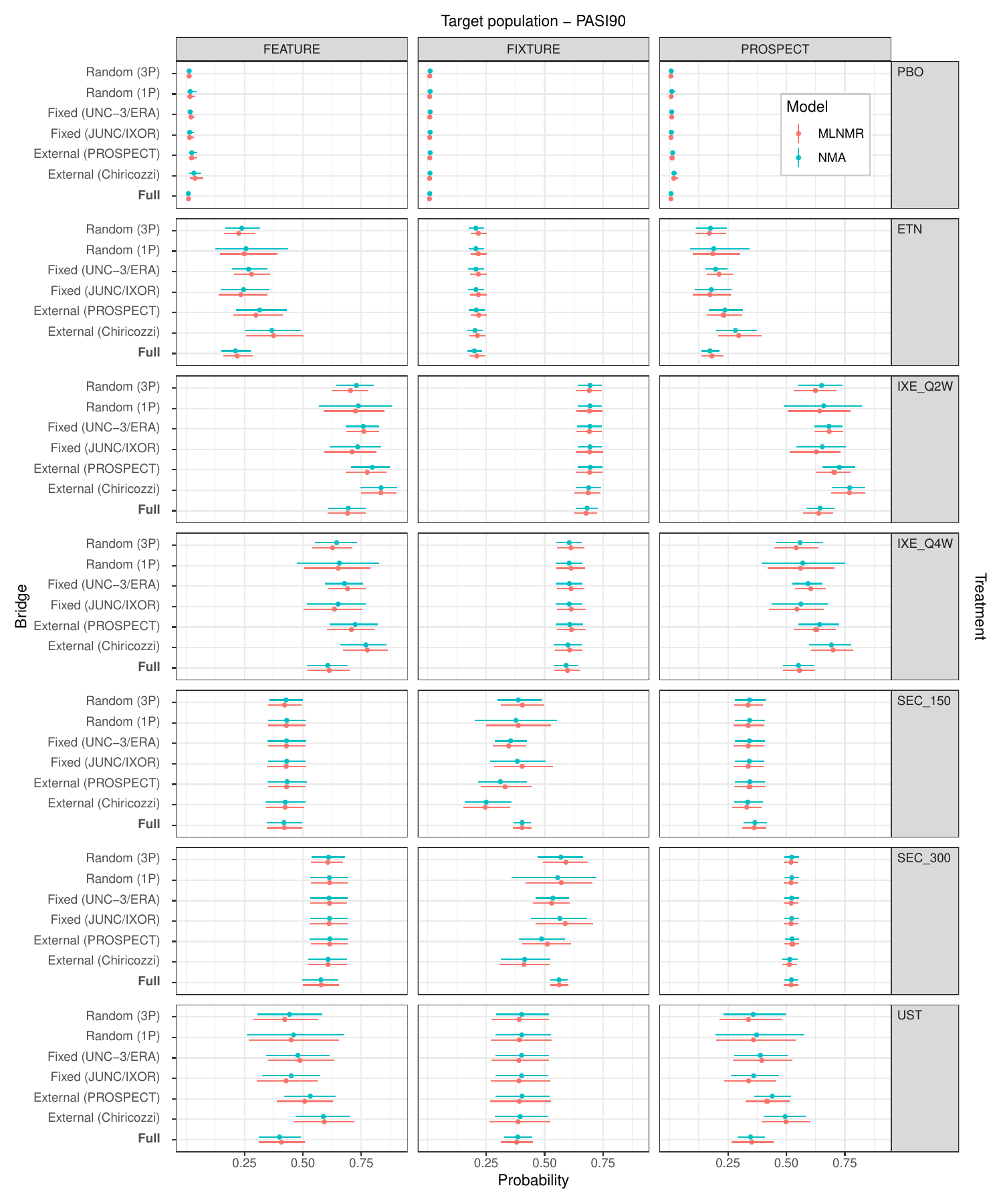}
    \caption{Estimated population-average probabilities of achieving at least PASI90 in the FEATURE, FIXTURE, and PROSPECT study populations. Results are shown by treatment and bridging method, with comparisons to the fully connected network. For each scenario, estimates from the covariate-adjusted model (ML-NMR) and the unadjusted model (NMA) are presented.}
    \label{fig:Probability_PASI90}
\end{figure}

\begin{figure}[htbp] 
    \centering
    \includegraphics[width=\textwidth]{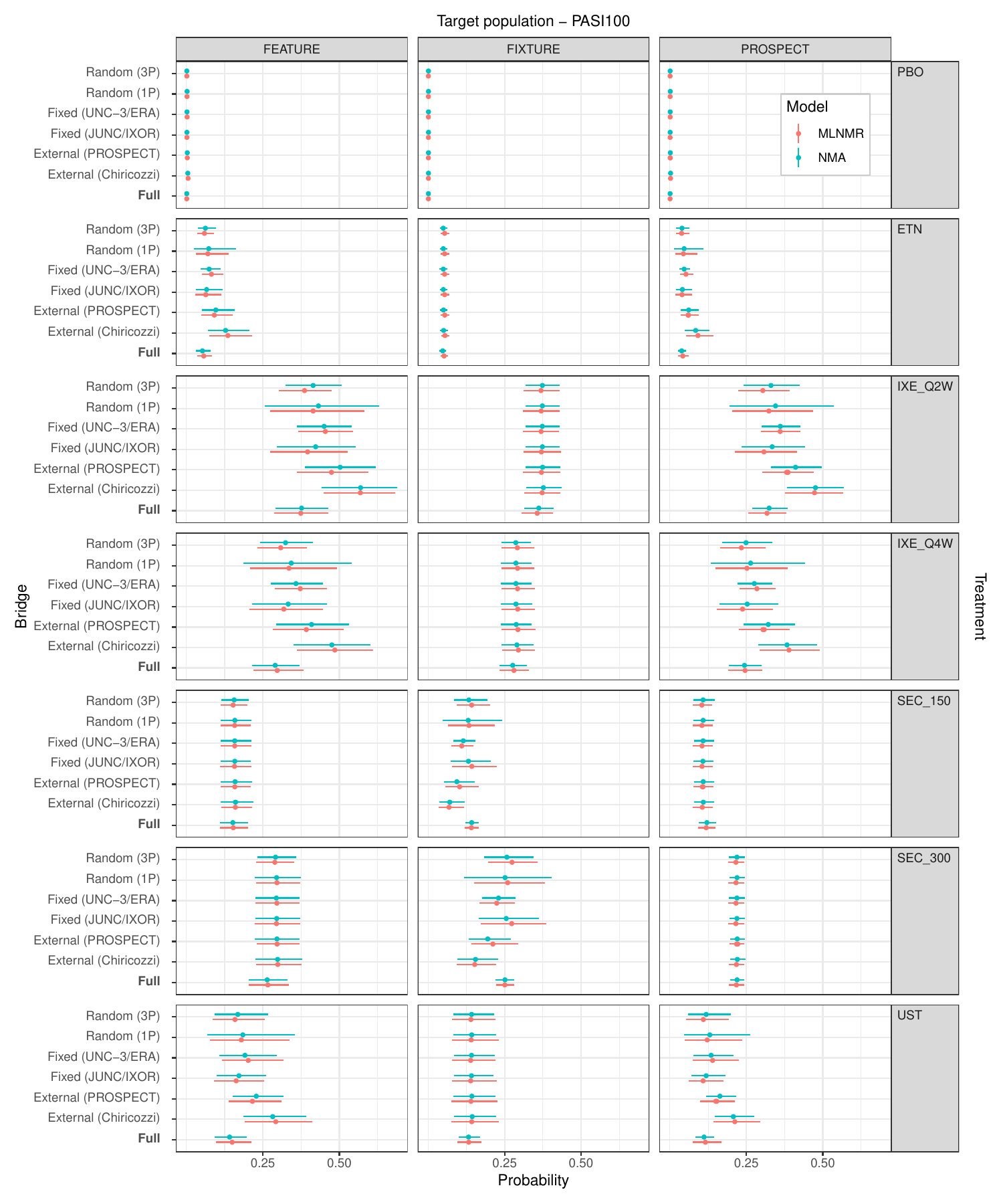}
    \caption{Estimated population-average probabilities of achieving at least PASI100 in the FEATURE, FIXTURE, and PROSPECT study populations. Results are shown by treatment and bridging method, with comparisons to the fully connected network. For each scenario, estimates from the covariate-adjusted model (ML-NMR) and the unadjusted model (NMA) are presented.}
    \label{fig:Probability_PASI100}
\end{figure}

\begin{figure}[htbp] 
    \centering
    \includegraphics[width=\textwidth]{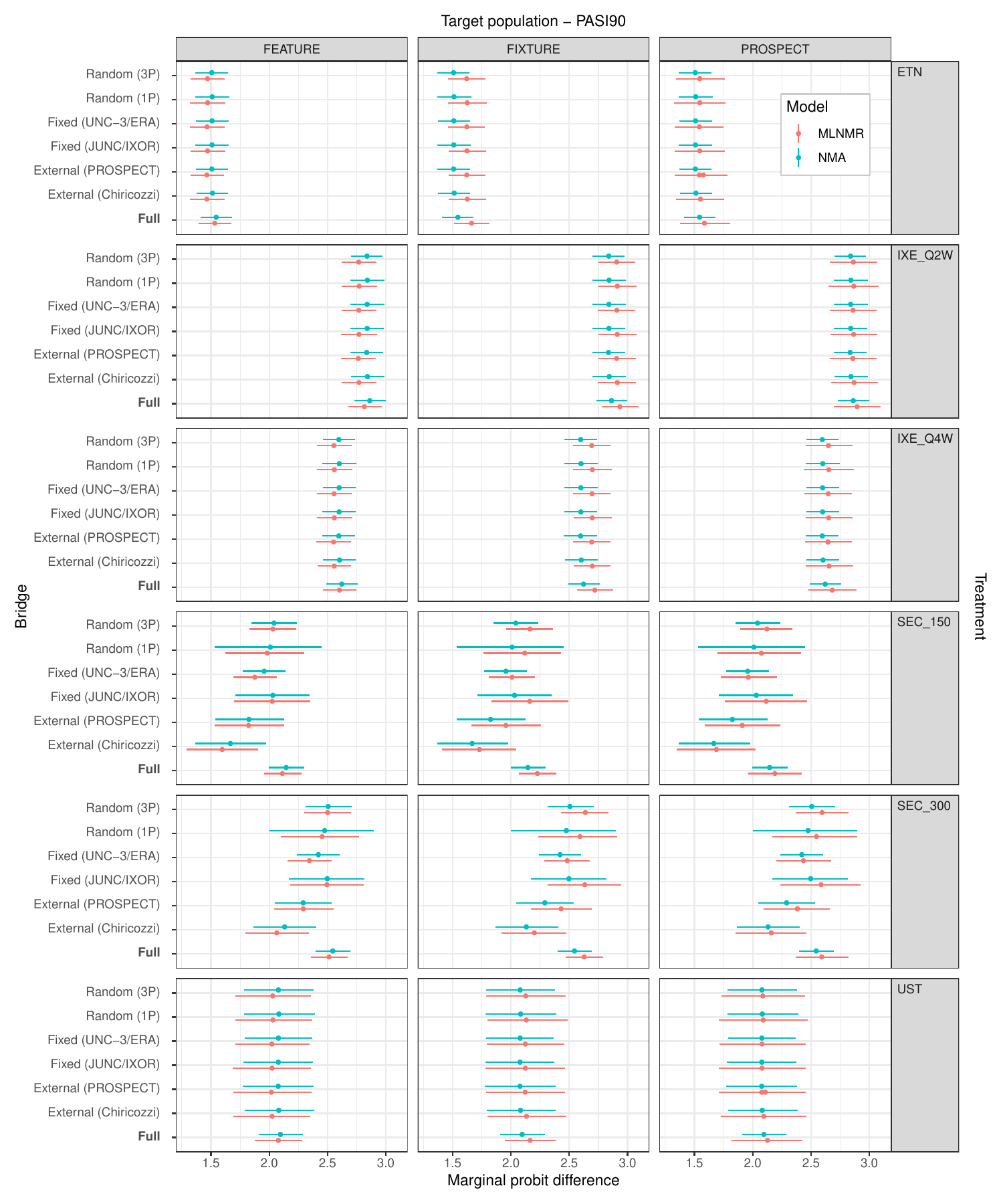}
    \caption{Estimated population-average relative effects of each treatment versus placebo (PBO) on the probit scale for PASI90, in the FEATURE, FIXTURE and PROSPECT populations. Results are shown by bridging method and compared with the fully connected network (Full), for the covariate-adjusted (ML-NMR) and unadjusted (NMA) models. Points are posterior means with 95\% credible intervals.}
    \label{fig:Probit_PASI90}
\end{figure}

\begin{figure}[htbp] 
    \centering
    \includegraphics[width=\textwidth]{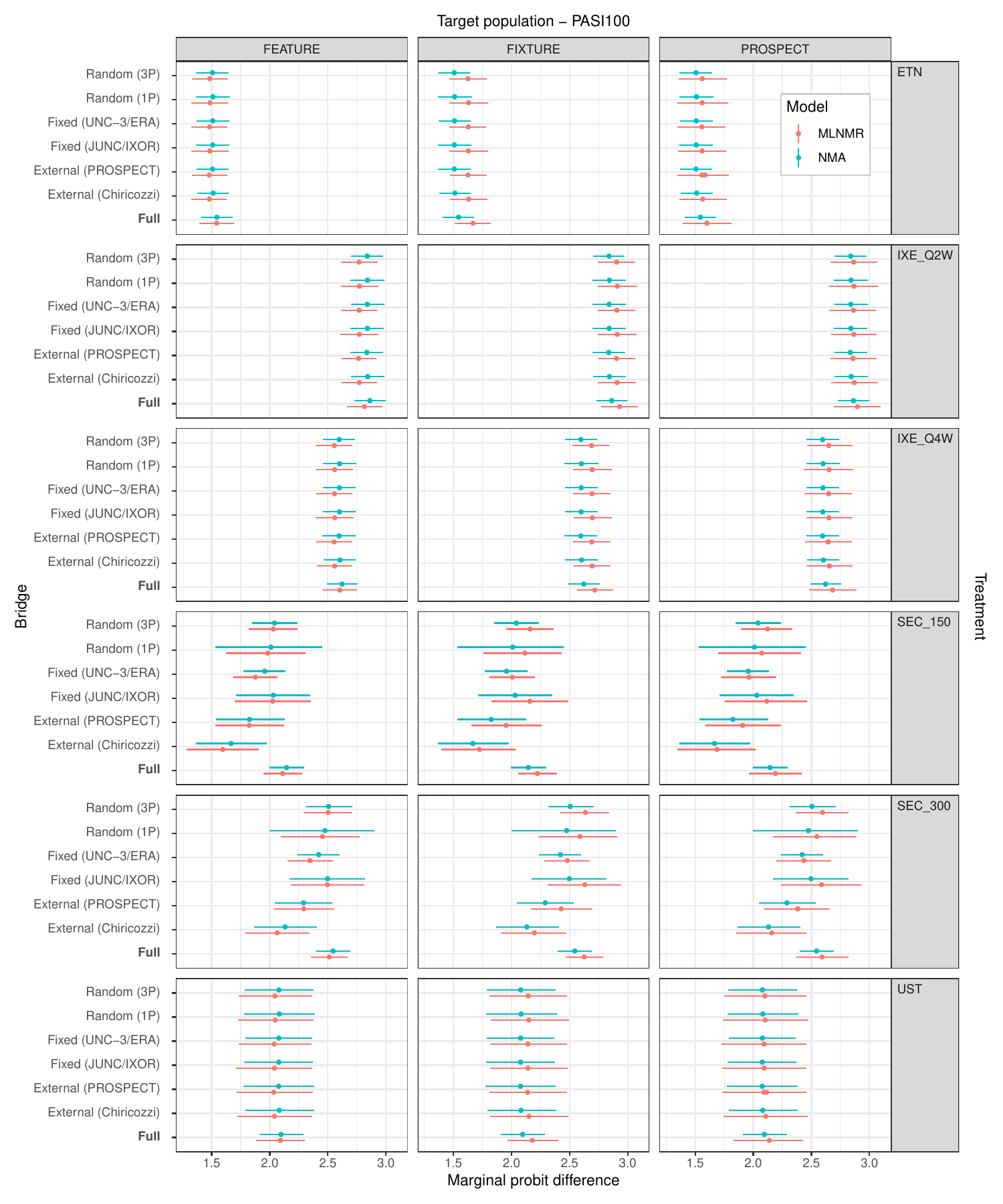}
    \caption{Estimated population-average relative effects of each treatment versus placebo (PBO) on the probit scale for PASI100, in the FEATURE, FIXTURE and PROSPECT populations. Results are shown by bridging method and compared with the fully connected network (Full), for the covariate-adjusted (ML-NMR) and unadjusted (NMA) models. Points are posterior means with 95\% credible intervals.}
    \label{fig:Probit_PASI100}
\end{figure}

\begin{figure}[htbp]
    \centering
    \includegraphics[width=0.9\textwidth]{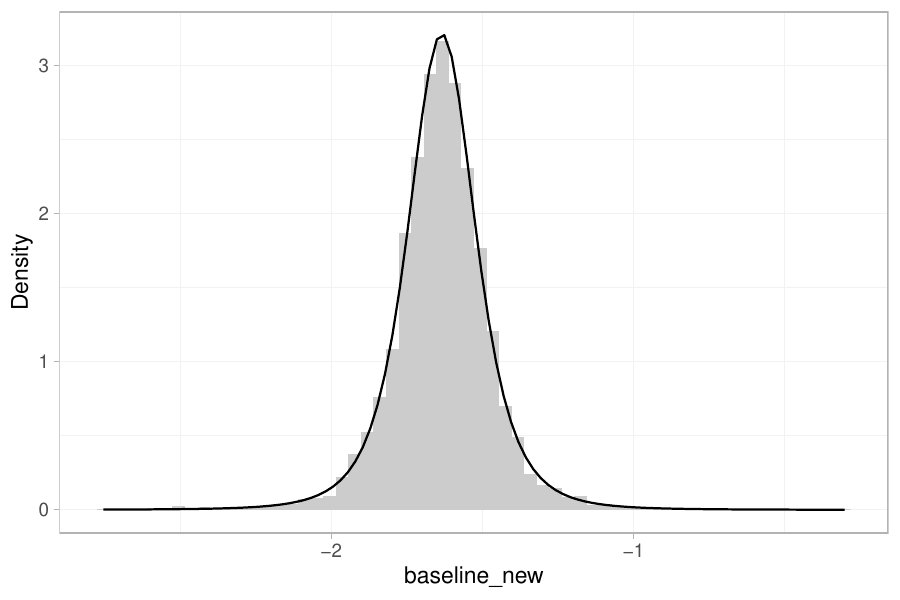}
    \caption{Posterior predictive distribution of the baseline intercept for a new study, $\mu_{new}$, from the Stage 1 baseline synthesis (grey histogram of MCMC draws), on the probit scale. The solid line is the Student-$t$ distribution fitted to these draws, which is used as the informative prior on the disconnected study baselines in Stage 2.}
    \label{fig:baseline_t_fit}
\end{figure}

\end{document}